\pdfoutput=1
\documentclass[a4paper,11pt]{article}
\usepackage{jheppub}
\usepackage{lineno}
\usepackage{eufrak}
\usepackage{caption}
\usepackage{subfigure}
\usepackage{amsmath}
\usepackage{slashed}
\usepackage{graphicx}
\usepackage{indentfirst}
\usepackage{bbm}
\usepackage{placeins}

\title{\boldmath Boundary Effects on Symmetry-Resolved R{\'e}nyi Entropy in Higher Dimensions}

\author[a]{Zekun Xu,}
\author[a]{Yang Bai,}
\author[a]{Hongfei Qian}
\author[a]{and Yang Zhou}

\emailAdd{zkxu22@m.fudan.edu.cn}
\emailAdd{yangbai23@m.fudan.edu.cn}
\emailAdd{22300290004@m.fudan.edu.cn}
\emailAdd{yang\_zhou@fudan.edu.cn}

\affiliation[a]{Department of Physics and Center for Field Theory and Particle Physics, Fudan University,\\
Shanghai 200433, China}

\abstract{
We study boundary effects on symmetry-resolved R{\'e}nyi entropy in higher-dimensional conformal field theories with $U(1)$-preserving boundary conditions at the entangling surface. For spherical regions, the small-$n$ limit separates bulk and boundary contributions in the thermal effective action, scaling as $V/n^{d-1}$ and $A_b/n^{d-2}$, respectively, where $V$ and $A_b$ are the regulated hyperbolic volume and boundary area. Under analyticity and uniformity assumptions, the fixed-charge entropy difference $S_n(Q)-S_n(\mu=0)$ contains a universal $\frac{d-1}{2}\log n$ term and a boundary-independent constant. Boundary dependence can first enter this difference at $O(n)$ through the boundary charge susceptibility and the $n=1$ sector probability, while the unresolved entropy at zero holonomy retains its boundary contributions. The charge distribution in the thermal ensemble on $H^{d-1}$ develops a Gaussian central profile as $n\to0$, with its variance determined at leading order by the bulk charge susceptibility. We verify these predictions for free Dirac fermions in $d=3,4,5,6$. For the four-dimensional Dirichlet scalar, an exact spectral
analysis confirms the leading terms and determines a
boundary-dependent $n\log n$ correction. A charged AdS black hole reproduces the leading bulk behavior provided that boundary corrections to the on-shell action are subleading.
}

\begin{document}
\maketitle
\flushbottom

\section{Introduction}
\label{sec:srre-intro}

In a continuum quantum field theory, one way to define a subsystem is to
excise a small neighborhood of the entangling surface and impose a
boundary condition on the resulting cut~\cite{Ohmori_2015_04}. The
choice can leave a finite imprint on the entanglement entropy. For an
interval in a two-dimensional conformal field theory (CFT), for example,
each endpoint contributes its Affleck--Ludwig boundary
entropy~\cite{Ohmori_2015_04,Affleck:1991tk,Cardy:2016fqc}. If the
boundary preserves a global $U(1)$ symmetry, one can also ask for the
R\'enyi entropy in a sector of fixed subsystem charge~\cite{Goldstein_2018_05}.
Does fixing the charge introduce any further dependence on the boundary
condition?

We address this question for a ball in the vacuum of a CFT in $d\geq 3$
spacetime dimensions. We compare the symmetry-resolved R\'enyi entropy
(SRRE) $S_n(Q)$ and the unresolved entropy $S_n(\mu=0)$ for the
\emph{same} boundary condition. We take $n\to0^+$ at fixed
$Q$ and fixed regulator. Under the assumptions stated below, the two
entropies share all boundary contributions through order $n^0$.
Their difference contains a universal $\frac{d-1}{2}\log n$ term and
a constant fixed by bulk thermal data and the regulated geometry.

In two spacetime dimensions without explicit boundary conditions, the SRRE has been computed for
free Dirac and complex scalar fields~\cite{Murciano:2020vgh}
and holographically in AdS$_3$/CFT$_2$~\cite{Zhao:2020qmn}. The role of the entangling boundary in symmetry resolution has been
studied in two-dimensional boundary
CFT~\cite{Di_Giulio_2023_07,Kusuki_2023_11,Gaur_2024_09}. For noninvertible symmetries, the boundary tube algebra
provides a generalization of the Affleck--Ludwig--Cardy
formula~\cite{PhysRevLett.133.251602}. In this case, the
difference between the resolved and unresolved entanglement
entropies of a single interval can retain a finite dependence
on the boundary conditions.
In two spatial dimensions, symmetry resolution has been studied
by multidimensional bosonization for a Fermi gas~\cite{TanRyu2020}
and by dimensional reduction for free bosons and
fermions~\cite{MurcianoRuggieroCalabrese2020}. The leading behavior of symmetry-resolved entanglement
entropy for free Fermi gases in general dimensions has
also been obtained in the large-region limit~\cite{Fraenkel_2020_03}.
For a disk in a three-dimensional CFT, the SRRE has also been
computed at large charge with a Neumann boundary
condition~\cite{Watanabe_2025_06}.
Kusuki, Ooguri and Pal used the high-temperature expansion to determine
the leading small-$n$ behavior of the unresolved entropy in general
dimensions and discussed symmetry resolution for finite
groups~\cite{Kusuki}.

For a continuous $U(1)$ symmetry, the number of appreciably populated
charge sectors can grow without bound as the temperature increases.
The width of the distribution then enters the entropy of each fixed
sector. Previous calculations of the SRRE in higher dimensions used a
large-volume expansion on hyperbolic space~\cite{Huang_2025_03} or a
heat kernel on a replica cone~\cite{Jing:2025pqw}. Neither calculation
imposes a physical boundary at the regulated cut. Here we ask how the
choice of boundary condition affects this width and, in turn, the SRRE.

The geometry explains why the boundary can matter even at large volume.
For a ball of radius $R$, the Casini--Huerta--Myers (CHM) map takes the
replica geometry to a thermal cylinder
$\mathcal M_n=S^1_\beta\times H^{d-1}$ with
$\beta=2\pi Rn$~\cite{Casini_2011_05,HungMyersSmolkinYale2011,Belin_2013_12}.
The regulated cut maps to a boundary at large hyperbolic
radius~\cite{Kusuki}. Let $V$ and $A_b$ be the volume and boundary area
measured in the unit-radius hyperbolic metric. As the radial cutoff is
removed, $A_b/V\to d-2$. Thus increasing $V$ does not suppress boundary
terms relative to bulk terms. We instead hold the cutoff fixed and take
$n\to0^+$. The leading bulk and boundary terms in the logarithm of the
partition function scale as $V/n^{d-1}$ and $A_b/n^{d-2}$,
respectively~\cite{Kusuki,Benjamin_2024_03}. The boundary term can
therefore diverge in this limit while remaining smaller than the bulk
term by a factor of order $n$.

Let $\rho_{A,a}$ be the reduced density matrix on the Hilbert space
$\mathcal H_{A,a}$ of the ball $A$ with conformal boundary condition $a$.
We assume that the subsystem admits a conserved charge $\hat Q_A$ with
$[\rho_{A,a},\hat Q_A]=0$ and that the resolved $U(1)$ has no uncanceled
perturbative 't~Hooft anomaly in this
construction~\cite{Thorngren:2020yht}. For a holonomy $e^{2\pi i\mu}$
around the thermal circle, the unnormalized charged moment, its Fourier
projection and the SRRE are~\cite{Goldstein_2018_05,Belin_2013_12}
\begin{equation}
\label{eq:srre-intro-moments}
\begin{aligned}
 Z_n(\mu)
 &= Z_1(\mu=0)^n\,
 \operatorname{tr}_{\mathcal H_{A,a}}\!
 \left(\rho_{A,a}^{\,n} e^{2\pi i\mu\hat Q_A}\right),\\
 Z_n(Q)
 &= \int_{-1/2}^{1/2} d\mu\,e^{-2\pi i\mu Q} Z_n(\mu),
 & S_n(Q)
 &=\frac{1}{1-n}\log\frac{Z_n(Q)}{Z_1(Q)^n}.
\end{aligned}
\end{equation}
We normalize the charge so that the occupied sectors lie on a single
shifted lattice $Q_0+\mathbb Z$ and their charge differences have
greatest common divisor one. The phase $e^{2\pi iQ_0}$ acquired by
$Z_n(\mu)$ under $\mu\to\mu+1$ then cancels in the Fourier integrand
for each allowed $Q$.

The normalized weights
\begin{equation}
\label{eq:srre-intro-weights}
 P_n(Q)=\frac{Z_n(Q)}{Z_n(\mu=0)},
 \qquad
 p(Q)=P_1(Q)
\end{equation}
distinguish the charge distribution at inverse temperature $2\pi Rn$
from the sector probabilities in the original reduced density matrix.
For a sector with $0<Z_1(Q)<\infty$, the entropy difference obeys
\begin{equation}
	\label{eq:srre-intro-identity}
	(1-n)\bigl[S_n(Q)-S_n(\mu=0)\bigr]
	=\log P_n(Q)-n\log p(Q).
\end{equation}
This identity isolates two possible sources of boundary dependence:
the distribution at high temperature and the normalization of the
sector at $n=1$.

To determine $P_n(Q)$, we use the leading bulk and boundary terms in
the local thermal effective action,
\begin{equation}
\label{eq:srre-intro-action}
 I_n(\mu)=-\log Z_n(\mu)
 =-\frac{V}{(2\pi n)^{d-1}}f(e^{2\pi i\mu})
  -\frac{A_b}{(2\pi n)^{d-2}}g(e^{2\pi i\mu})
  +\cdots .
\end{equation}
The bulk coefficient $f(1)$ and the boundary coefficient $g(1)$ both
contribute to the unresolved entropy. In the normalized moment, only
the variation of $f$ and $g$ with the holonomy survives. The width of
the Fourier saddle is set by the bulk and boundary susceptibilities
\begin{equation}
\label{eq:srre-intro-susceptibilities}
 \chi_f
 =-\left.\partial_\mu^2 f(e^{2\pi i\mu})\right|_{\mu=0}>0,
 \qquad
 \chi_g
 =-\left.\partial_\mu^2 g(e^{2\pi i\mu})\right|_{\mu=0}.
\end{equation}
In the analytic regime we assume a finite thermal trace, charge
conjugation symmetry and coefficient functions that are even and
analytic near $\mu=0$. We require the thermal expansion to hold
uniformly on the scale $\mu=O(\sqrt{n^{d-1}/V})$ that dominates the
projection, with uniform suppression away from the origin.
Section~\ref{sec:srre-saddle} specifies the bounds on the remainder needed for the
Fourier integral and its first two charge derivatives.

At fixed $Q$ and fixed geometry, we obtain
\begin{equation}
\label{eq:srre-intro-entropy}
\begin{aligned}
 S_n(Q)-S_n(\mu=0)
 &=\frac{d-1}{2}\log n
   -\frac12\log\frac{V\chi_f}{(2\pi)^d}
   +\frac{d-1}{2}\,n\log n\\
 &\quad -n\left[
      \frac12\log\frac{V\chi_f}{(2\pi)^d}
      +\log p(Q)
      +\frac{\pi A_b\chi_g}{V\chi_f}
      \right]
   +O(n^2|\log n|).
\end{aligned}
\end{equation}
The logarithm reflects the growing width of the charge distribution.
As the Fourier saddle narrows, the weight of each fixed sector falls
as $n^{(d-1)/2}$ at fixed $V$. The Gaussian integral over one $U(1)$
holonomy fixes the constant term in the entropy difference, which
depends on $\chi_f$ and $V$ but is independent of both $Q$ and $a$.
Boundary dependence can first enter at order $n$ through $\chi_g$ and
$p(Q)$. 

We also compute the charge curvature $\partial_Q^2\log Z_n(Q)$ to isolate the high-temperature boundary condition.
Although the charge is quantized, the Fourier integral over
$[-1/2,1/2]$ defines a continuous interpolation of $Z_n(Q)$.
Taking derivatives with respect to $Q$, we obtain
\begin{equation}
\label{eq:srre-intro-curvature}
 \partial_Q^2\log Z_n(Q)
 =-\frac{(2\pi)^{d+1}n^{d-1}}{V\chi_f}
  +\frac{(2\pi)^{d+2}A_b\chi_g\,n^d}{(V\chi_f)^2}
  +O(n^{d+1}).
\end{equation}
If the estimates for the Fourier integral hold uniformly for
$Q=O(\sqrt{V/n^{d-1}})$, the charge distribution $P_n(Q)$ is
asymptotically Gaussian in this regime, in agreement with
\cite{Kang_2023_01} up to a normalization factor. The variance can be obtained independently
of the Gaussian approximation by differentiating $\log Z_n(\mu)$
twice with respect to $\mu$ at $\mu=0$. This gives
\begin{equation}
	\label{eq:srre-intro-variance}
	\operatorname{Var}_{\mathcal M_n}(Q)
	=\frac{V\chi_f}{(2\pi)^{d+1}n^{d-1}}
	+\frac{A_b\chi_g}{(2\pi)^d n^{d-2}}
	+O(n^{3-d}).
\end{equation}
The boundary contribution to the variance is suppressed by one power
of $n$ relative to the bulk contribution. In the Gaussian approximation,
$\partial_Q^2\log Z_n(Q)$ is the negative inverse variance, so the
first boundary correction to the charge curvature is of order $n^d$.
Unlike the entropy difference, neither quantity requires the sector
probability $p(Q)$ at $n=1$ as an additional input.

We verify the analytic expansion for free Dirac fermions in
$d=3,4,5,6$ with mixed boundary conditions, for which $\chi_g=0$.
In odd dimensions, we use a doubled, parity-invariant representation.
For a massless complex scalar, the holonomy-induced mass of the lowest
Matsubara mode vanishes at $\mu=0$. The high-temperature expansion at
fixed holonomy therefore may not be uniform in the region that
dominates the Fourier integral. For the four-dimensional complex scalar
with Dirichlet boundary conditions, we compute the small-$n$ expansion
using the exact spectrum. The leading logarithmic and constant terms
in the entropy difference agree with the general result, while the
coefficient of $n\log n$ is $3/2-3A_b/(4V)$ instead of $3/2$.
The $\sqrt n$ term obtained from the truncated heat-kernel expansion
is absent in the exact calculation.

The remainder of the paper is organized as follows.
In Section~\ref{sec:srre-thermal}, we derive the fixed-charge results from the thermal
effective action. Section~\ref{S3} is devoted to the free-field calculations.
In Section~\ref{S4}, we reproduce the leading bulk contributions using a
charged topological AdS black hole, under the assumption that boundary
corrections to the on-shell action and its relevant holonomy derivatives
are subleading. We conclude with a discussion in Section~\ref{S5}.
Appendices~\ref{two-dimensional}--\ref{AppendixC}
examine two-dimensional free fields, the Neumann zero mode
and open--closed channel duality.
Appendix~\ref{AppendixD} gives the exact spectral analysis
of the four-dimensional Dirichlet scalar.

\section{SRRE from the thermal effective action}
\label{sec:srre-thermal}

For a ball of radius $R$ in the $U(1)$-invariant vacuum, the CHM map
relates the R\'enyi index to the inverse temperature on hyperbolic
space by $\beta=2\pi Rn$~\cite{Casini_2011_05,Belin_2013_12}. We take $n\to0^+$ at fixed spatial cutoff. In the ratio
$Z_n(Q)/Z_n(\mu=0)$, the normalization cancels the boundary
contribution proportional to $g(1)$ exactly. In the analytic
regime, the Fourier saddle approaches $\mu=0$ at fixed $Q$,
so the leading boundary correction to the normalized weight
is determined by the boundary susceptibility $\chi_g$.

\subsection{Thermal effective action with a \texorpdfstring{$U(1)$}{U(1)} holonomy}
\label{sec:srre-action}

Consider a CFT on $S^1_\beta\times\Sigma$, where $\Sigma$ is a
$(d-1)$-dimensional manifold with boundary $\partial\Sigma$.
We write the stationary metric in Kaluza--Klein (KK) form,
\begin{equation}
\label{eq:srre-kk}
 ds^2=g_{ij}\,dx^i dx^j
 +e^{2\phi}\bigl(d\tau+A_i^{\rm KK}\,dx^i\bigr)^2,
 \qquad \tau\sim\tau+1.
\end{equation}
The proper circumference of the thermal circle is $e^\phi$. On a
direct product, $e^\phi=\beta$. We use the spatial metric
$\hat g_{ij}=e^{-2\phi}g_{ij}$ to measure lengths in thermal units.
For a flat background $U(1)$ connection $\mathcal A$, the holonomy
around the circle is $u=\exp(i\oint_{S^1_\beta}\mathcal A)=e^{2\pi i\mu}$.
We take $\mu$ to be constant on $\Sigma$.

Suppose that the bulk and boundary modes integrated out in the thermal
reduction have correlation lengths of order $\beta$ or less. If the
geometry varies slowly on this scale, the parity-even part of the
thermal effective action has a local derivative
expansion~\cite{Benjamin_2024_03,Kusuki},
\begin{equation}
\label{eq:srre-local}
\begin{aligned}
 I_n(\mu)
 &=\int_\Sigma d^{d-1}x\,\sqrt{\hat g}\,
   \bigl[-f(u)+c_1(u)\hat{\mathcal R}
   +c_2(u)F^{\rm KK}_{ij}F_{\rm KK}^{ij}+\cdots\bigr]\\
 &\quad+\int_{\partial\Sigma}d^{d-2}x\,\sqrt{\hat\sigma}\,
   \bigl[-g(u)+b_1(u)\hat K+b_2(u)\hat{\mathcal R}_{\partial}
   +\cdots\bigr].
\end{aligned}
\end{equation}
Here $I_n(\mu)=-\log Z_n(\mu)$ near $\mu=0$,
$F^{\rm KK}=dA^{\rm KK}$ and $\hat{\mathcal R}$ is the scalar
curvature of $\hat g$. Indices are raised with $\hat g$.
On $\partial\Sigma$, $\hat\sigma$ denotes the induced metric,
$\hat K$ the trace of the extrinsic curvature and
$\hat{\mathcal R}_{\partial}$ the intrinsic scalar curvature.
The ellipses stand for other terms with two or more derivatives.
Purely geometric contributions from the Weyl anomaly cancel in
$Z_n(\mu)/Z_n(\mu=0)$.

At zero holonomy the leading free energy densities in the bulk and
on the boundary are $-f(1)T^d$ and $-g(1)T^{d-1}$, respectively,
where $T=\beta^{-1}$. The coefficient $g(1)$ depends on the boundary
condition. In $d=2$ it is the Affleck--Ludwig entropy of a single
endpoint~\cite{Affleck:1991tk}.

Local counterterms in the original $d$-dimensional theory cannot
shift either coefficient. On a direct product with fixed spatial
geometry, integrating a geometric counterterm over the thermal circle
gives a factor of $\beta$, whereas the two terms in the action scale
as $\beta^{1-d}$ and $\beta^{2-d}$. Counterterms built from the
background field strength vanish for a flat connection.

\subsection{Charge lattice and the fixed-charge saddle}
\label{sec:srre-saddle}

We choose the regulator so that the boundary lies at constant
$\rho=\rho_*$ in the CHM frame, and impose the conformal boundary
condition $a$ there. Defining $\epsilon=R-r$ on the $t_E=0$ slice
inside the ball gives
$\rho_*=\log[(2R-\epsilon)/\epsilon]\simeq\log(2R/\epsilon)$.
We hold $\rho_*$ fixed as $n\to0^+$. In thermal units the CHM metric is
\begin{equation}
\label{eq:srre-chm}
 d\hat s^2=d\tau^2+
 \frac{d\rho^2+\sinh^2\!\rho\,d\Omega_{d-2}^2}{(2\pi n)^2},
 \qquad
 0\leq\rho\leq\rho_*\simeq\log\frac{2R}{\epsilon}.
\end{equation}
Let $V$ and $A_b$ denote the volume and boundary area of the regulated
ball in the unit-radius hyperbolic metric. In \eqref{eq:srre-chm}
these become $V/(2\pi n)^{d-1}$ and $A_b/(2\pi n)^{d-2}$.
The ratio of boundary area to volume in thermal units is
$2\pi n A_b/V$. For $d\geq3$, $A_b/V\to d-2$ as the cutoff
is removed, so the suppression of the boundary term comes from $n$.
Since $F^{\rm KK}=0$, $\hat{\mathcal R}=O(n^2)$ and $\hat K=O(n)$,
the terms proportional to $c_1$ and $b_1$ in \eqref{eq:srre-local}
are both of order $n^2$ relative to the leading bulk term.

We take $a$ to preserve the $U(1)$ symmetry and to admit a conserved
subsystem charge $\hat Q_A$. We assume that this $U(1)$ has no
uncanceled perturbative 't~Hooft anomaly in our
construction~\cite{Thorngren:2020yht}. Since the vacuum is
invariant, $[\rho_{A,a},\hat Q_A]=0$. Denoting the projector onto
the charge-$Q$ sector by $\Pi_Q$, we have
\begin{equation}
\label{eq:srre-projector}
\begin{aligned}
 Z_n(Q)&=Z_1(\mu=0)^n
 \operatorname{tr}_{\mathcal H_{A,a}}(\Pi_Q\rho_{A,a}^{\,n})\geq0,\\
 Z_n(\mu)&=\sum_{Q\in\mathcal Q_a}Z_n(Q)e^{2\pi i\mu Q},
 \qquad \mathcal Q_a=Q_0+\mathbb Z .
\end{aligned}
\end{equation}
We assume a finite thermal trace. The characteristic function of
the charge distribution in \eqref{eq:srre-intro-weights} and its
transformation under a unit shift of $\mu$ are
\begin{equation}
	\label{eq:srre-phase}
	\begin{aligned}
		\Phi_n(\mu)
		&\equiv\frac{Z_n(\mu)}{Z_n(\mu=0)}
		=\sum_{Q\in\mathcal Q_a}P_n(Q)e^{2\pi i\mu Q},\quad \Phi_n(\mu+1)=e^{2\pi iQ_0}\Phi_n(\mu).
	\end{aligned}
\end{equation}
For $Q\in\mathcal Q_a$ the Fourier factor $e^{-2\pi i\mu Q}$ acquires
the opposite phase, so the integrand is periodic even when $Z_n(\mu)$
is not~\cite{Di_Giulio_2023_07,Gaur_2024_09}. The phase in
\eqref{eq:srre-phase} is a property of the full trace. The local
coefficients in \eqref{eq:srre-local} depend only on $u$.

We normalize the charge so that
\begin{equation}
\label{eq:srre-span}
 \gcd\bigl\{|Q-Q'|:\ Z_n(Q)Z_n(Q')>0,\ Q\ne Q'\bigr\}=1 .
\end{equation}
Since $Z_n(Q)\geq0$,
\begin{equation}
\label{eq:srre-bound}
 |Z_n(\mu)|\leq\sum_Q Z_n(Q)=Z_n(\mu=0).
\end{equation}
Equality holds precisely when $\mu(Q-Q')\in\mathbb Z$ for every pair
of occupied charges. By \eqref{eq:srre-span}, $|Z_n(\mu)|$ has a
unique maximum at $\mu=0$ in $[-1/2,1/2)$. To neglect the rest of the integration interval as $n\to0^+$,
we also need a bound on $|\Phi_n(\mu)|$ away from this maximum.

We assume charge conjugation symmetry, so that $Z_n(\mu)$ is real
and even. The lattice must then be invariant under $Q\to-Q$, which
allows $Q_0=0$ or $1/2$ modulo integers. In the Ramond sector of
Appendix~\ref{two-dimensionalf}, for example, the charged moment is even and
antiperiodic. The shift $Q'=Q-1/2$ restores periodicity, but charge
conjugation now acts as $Q'\to-Q'-1$. The Fourier projection is well
defined in either convention despite this mixed anomaly.

In the analytic regime for $d\geq3$, we assume that the thermal
expansion can be differentiated twice at $\mu=0$, giving
\begin{equation}
	\label{eq:srre-kappa}
	\kappa_n\equiv\left.\partial_\mu^2 I_n(\mu)\right|_{\mu=0}
	=\frac{V\chi_f}{(2\pi n)^{d-1}}
	+\frac{A_b\chi_g}{(2\pi n)^{d-2}}+O(n^{3-d}),
\end{equation}
where $\chi_f>0$ and $\chi_g$ are defined in
\eqref{eq:srre-intro-susceptibilities}. We place no restriction
on the sign of $\chi_g$. We define the large parameter $\Lambda_n$ and the rescaled charge
$q$ by
\begin{equation}
	\label{eq:srre-q}
	\Lambda_n\equiv\frac{V}{n^{d-1}},
	\qquad
	q\equiv\frac{Q}{\sqrt{\Lambda_n}}.
\end{equation}
The width of the Gaussian in $\mu$ is $\kappa_n^{-1/2}$, of order
$\Lambda_n^{-1/2}$. Across this interval the Fourier phase varies by
an amount of order $q$.

We assume that $|\Phi_n(\mu)|$ is exponentially small in $\Lambda_n$
outside any fixed neighborhood of the origin in $[-1/2,1/2]$ and
that the real branch of $I_n$ admits the uniform expansion
\begin{equation}
	\label{eq:srre-taylor}
	I_n(\mu)-I_n(0)
	=\tfrac12\kappa_n\mu^2+O(\Lambda_n\mu^4)
\end{equation}
in a fixed neighborhood of $\mu=0$.
Since $\kappa_n/\Lambda_n\to\chi_f/(2\pi)^{d-1}>0$, the error in
the Gaussian approximation to $\Phi_n(\mu)$ is bounded by
$C x^4 e^{-c x^2}/\Lambda_n$ in a sufficiently small fixed
neighborhood, where $x=\sqrt{\Lambda_n}\,\mu$ and $C,c>0$ are
independent of $n$. The Fourier projection therefore gives
\begin{equation}
	\label{eq:srre-fourier}
	\begin{aligned}
		P_n(Q)
		&=\int_{-1/2}^{1/2}d\mu\,\Phi_n(\mu)e^{-2\pi i\mu Q}\\
		&=\sqrt{\frac{2\pi}{\kappa_n}}\,
		\exp\!\left(-\frac{2\pi^2Q^2}{\kappa_n}\right)
		\bigl[1+r_n(q)\bigr].
	\end{aligned}
\end{equation}
The first line defines the interpolation to real $Q$.
Each $q$-derivative inserts a factor $-2\pi i x$, and the error
bound remains integrable with weights $1$, $x$ and $x^2$.
Since the rescaled Gaussian transform is bounded away from zero
on compact intervals, for every fixed $M>0$ we have
\begin{equation}
	\label{eq:srre-errors}
	\sup_{|q|\leq M}|\partial_q^k r_n(q)|
	=O(\Lambda_n^{-1})=O(n^{d-1}),
	\qquad k=0,1,2.
\end{equation}

The calculation so far uses only real $\mu$. If $I_n$ is holomorphic
and \eqref{eq:srre-taylor} holds uniformly in a fixed disk about the
origin, we can also locate the saddle. Solving
$I_n'(\mu_*)=-2\pi iQ$ near $\mu=0$ gives
\begin{equation}
\label{eq:srre-stationary}
 \mu_*=-\frac{2\pi iQ}{\kappa_n}
       +O\!\left(\left|\frac{Q}{\Lambda_n}\right|^3\right).
\end{equation}
For $|Q|\ll\Lambda_n$ the saddle lies close to the origin. Its
displacement becomes comparable to the Gaussian width already at
$|Q|\sim\sqrt{\Lambda_n}$.

Substituting $Z_n(Q)=Z_n(\mu=0)P_n(Q)$ and $Z_1(Q)=Z_1(\mu=0)p(Q)$
into the definition of the SRRE gives
\begin{equation}
\label{eq:srre-identity}
 S_n(Q)-S_n(\mu=0)
 =\frac{\log P_n(Q)-n\log p(Q)}{1-n},
 \qquad p(Q)=P_1(Q).
\end{equation}
We restrict to sectors with $0<Z_1(Q)<\infty$. The small-$n$
expansion determines $P_n(Q)$ at high temperature, whereas $p(Q)$
must be evaluated at $n=1$.

\subsection{Leading SRRE coefficients and charge scaling regimes}
\label{sec:srre-regimes}
\paragraph{Fixed charge.}
At fixed $Q$, both the exponent in \eqref{eq:srre-fourier} and
$r_n(q)$ are $O(\Lambda_n^{-1})$. For $d\geq3$ the Gaussian
normalization therefore determines $\log P_n(Q)$ through order
$n$. We find
\begin{equation}
	\label{eq:srre-log-weight}
	\begin{aligned}
		\log P_n(Q)
		&=\frac12\log\frac{2\pi}{\kappa_n}+O(\Lambda_n^{-1})\\
		&=\frac{d-1}{2}\log n
		-\frac12\log\frac{V\chi_f}{(2\pi)^d}
		-\frac{\pi A_b\chi_g}{V\chi_f}\,n+O(n^2).
	\end{aligned}
\end{equation}
Substitution into \eqref{eq:srre-identity} gives
\begin{equation}
\label{eq:srre-fixed}
\begin{aligned}
 S_n(Q)-S_n(\mu=0)
 &=\frac{d-1}{2}\log n-\frac12\log\frac{V\chi_f}{(2\pi)^d}
   +\frac{d-1}{2}\,n\log n\\
 &\quad-n\left[\frac12\log\frac{V\chi_f}{(2\pi)^d}
   +\log p(Q)+\frac{\pi A_b\chi_g}{V\chi_f}\right]
   +O(n^2|\log n|).
\end{aligned}
\end{equation}
The $n\log n$ term comes from expanding $1/(1-n)$ in
\eqref{eq:srre-identity}. At fixed geometry and charge normalization,
the constant depends only on $\chi_f$ and $V$. The term proportional
to $g(1)$ cancels between the two entropies. At order $n$ the
boundary condition can affect both $\chi_g$ and $p(Q)$. 

For the curvature of $\log Z_n(Q)$ we can work directly with
\eqref{eq:srre-fourier}, since $Z_n(\mu=0)$ is independent of $Q$.
Using $\partial_Q=\Lambda_n^{-1/2}\partial_q$ and
\eqref{eq:srre-errors}, we obtain
\begin{equation}
\label{eq:srre-curvature}
\begin{aligned}
 \partial_Q^2\log Z_n(Q)
 &=-\frac{4\pi^2}{\kappa_n}+O(\Lambda_n^{-2})\\
 &=-\frac{(2\pi)^{d+1}n^{d-1}}{V\chi_f}
  +\frac{(2\pi)^{d+2}A_b\chi_g\,n^d}{(V\chi_f)^2}
  +O(n^{d+1}).
\end{aligned}
\end{equation}
Alternatively, one can take the second difference
$\log[Z_n(Q+1)Z_n(Q-1)/Z_n(Q)^2]$ on the charge lattice, provided
all three sectors are occupied. For the quadratic exponent the
second difference equals the second derivative, and
\eqref{eq:srre-errors} bounds the remaining contribution by
$O(\Lambda_n^{-2})$ in either case.

\paragraph{Central region.}
When $Q$ grows as $\sqrt{\Lambda_n}$, the Gaussian exponent remains
finite. In terms of $Z_n^{\rm re}(q)=Z_n(q\sqrt{\Lambda_n})$,
\eqref{eq:srre-curvature} reads
\begin{equation}
\label{eq:srre-central}
 \partial_q^2\log Z_n^{\rm re}(q)
 =-\frac{(2\pi)^{d+1}}{\chi_f}
  +\frac{(2\pi)^{d+2}A_b\chi_g}{V\chi_f^2}\,n+O(n^2).
\end{equation}
At fixed nonzero $q$, the Gaussian exponent now contributes to the
entropy at order one. Moreover, $Q$ grows without bound, so estimating
$n\log p(Q)$ requires the large-$Q$ behavior of the distribution at
$n=1$. The fixed-charge expansion \eqref{eq:srre-fixed} therefore
does not apply in this regime.

\paragraph{Compact boson in two dimensions.}
In $d=2$ the error in \eqref{eq:srre-fourier} can contribute at
order $n$. We can still check the leading terms for the compact
boson with $c=1$ and Luttinger parameter $K=1$. Consider an interval
of length $\ell$ with the same boundary condition at both ends and
set $V=2\log(\ell/\epsilon)$. For $V/n\gg1$ the partition functions
are~\cite{Kusuki_2023_11}
\begin{equation}
\label{eq:srre-compact}
\begin{aligned}
 Z_n(\mu=0)&\sim|\langle\tilde a|0\rangle|^2\,e^{cV/(12n)},\\
 Z_n(Q)&\sim|\langle\tilde a|0\rangle|^2
  \sqrt{\frac{\pi n}{V}}\,
  \exp\!\left(\frac{cV}{12n}-\frac{\pi^2nQ^2}{V}\right).
\end{aligned}
\end{equation}
The boundary overlap $|\langle\tilde a|0\rangle|^2$ cancels in
$P_n(Q)$. Both the prefactor and the coefficient of $Q^2$ agree
with \eqref{eq:srre-fourier} for $\chi_f=4\pi$.

\subsection{Gaussian charge distribution and asymptotic equipartition}
\label{sec:srre-gaussian}

On the regulated thermal manifold
$\mathcal M_n=S^1_{\beta}\times H^{d-1}$, the probability of
measuring charge $Q$ is $P_n(Q)$. Charge conjugation sets the mean
charge to zero. Differentiating the logarithm of the characteristic
function in \eqref{eq:srre-phase} at the origin gives
\begin{equation}
	\label{eq:srre-variance-exact}
	\langle Q\rangle_n=0,\qquad
	\operatorname{Var}_{\mathcal M_n}(Q)
	=-\frac{1}{4\pi^2}
	\left.\partial_\mu^2\log\Phi_n(\mu)\right|_{\mu=0}
	=\frac{\kappa_n}{4\pi^2}.
\end{equation}
Substituting \eqref{eq:srre-kappa}, we find
\begin{equation}
\label{eq:srre-variance}
\begin{aligned}
 \operatorname{Var}_{\mathcal M_n}(Q)
 &=\frac{V\chi_f}{(2\pi)^{d+1}n^{d-1}}
  +\frac{A_b\chi_g}{(2\pi)^d n^{d-2}}+O(n^{3-d}),\\
 \operatorname{Var}_{\mathcal M_n}(q)
 &=\frac{\chi_f}{(2\pi)^{d+1}}
  +\frac{A_b\chi_g}{(2\pi)^d V}\,n+O(n^2).
\end{aligned}
\end{equation}
The boundary term in the variance scales as $n^{2-d}$. Its ratio
to the leading bulk term is $2\pi n A_b\chi_g/(V\chi_f)$.

Writing $\sigma_n^2=\operatorname{Var}_{\mathcal M_n}(Q)$, we obtain
from \eqref{eq:srre-fourier}
\begin{equation}
	\label{eq:srre-profile}
	P_n(Q)=\frac{1}{\sqrt{2\pi\sigma_n^2}}\,
	e^{-Q^2/(2\sigma_n^2)}
	\bigl[1+O(\Lambda_n^{-1})\bigr]
\end{equation}
uniformly for bounded $q$. The leading Gaussian agrees with
\cite{Kang_2023_01}. The prefactor in \eqref{eq:srre-fourier} follows from normalization on the unit-spaced charged lattice. The variance formula
\eqref{eq:srre-variance-exact} is exact, whereas
$\partial_Q^2\log Z_n(Q)\simeq-1/\sigma_n^2$ follows from the
Gaussian approximation together with \eqref{eq:srre-errors}.

The width in units of the charge spacing is
\begin{equation}
\label{eq:srre-width}
 \Delta Q_n=\sigma_n\sim
 \sqrt{\frac{V\chi_f}{(2\pi)^{d+1}n^{d-1}}}\gg1 .
\end{equation}
As $n\to0^+$, the spacing $\delta q=\Lambda_n^{-1/2}$ of the
rescaled charges tends to zero. The probability per unit $q$ tends to
\begin{equation}
\label{eq:srre-density}
 \mathcal P_n(q)\equiv\frac{P_n(Q)}{\delta q}
 \ \longrightarrow\
 \mathcal P(q)=\sqrt{\frac{(2\pi)^d}{\chi_f}}\,
 \exp\!\left[-\frac{(2\pi)^{d+1}}{2\chi_f}q^2\right].
\end{equation}
On any fixed interval of $q$, the convergence is uniform and the
sum over charges becomes a Riemann integral. Since the variance of
$q$ remains bounded, the probability of $|q|>M$ is at most $C/M^2$
for all sufficiently small $n$. Taking $M\to\infty$ after $n\to0^+$
then gives convergence in distribution on $\mathbb R$.
For $|Q|\gg\sigma_n$, the Fourier integral requires a separate
analysis.

For long intervals, leading-order equipartition has been found
among fixed $U(1)$ charges in critical chains~\cite{Xavier_2018_07}
and among fixed representations in Wess--Zumino--Witten
models~\cite{Calabrese:2021wvi}. Here, as $n\to0^+$, any two
fixed charges $Q$ and $Q'$ approach the center of the rescaled
Gaussian. For $p(Q),p(Q')>0$, the common Gaussian normalization
cancels in the entropy difference. From
\eqref{eq:srre-fourier} and \eqref{eq:srre-identity} we find, for
$d\geq3$,
\begin{equation}
	\label{eq:srre-sector-difference}
	S_n(Q)-S_n(Q')
	=-n\log\frac{p(Q)}{p(Q')}+O(n^2).
\end{equation}
Equipartition therefore holds through order $n\log n$. At order $n$,
the entropy difference depends only on $p(Q)/p(Q')$. For either sector,
\begin{equation}
\label{eq:srre-equipartition}
 S_n(Q)-S_n(\mu=0)=\log P_n(Q)+o(1)<0
 \qquad(n\to0^+).
\end{equation}
The inequality holds for sufficiently small $n$, since $P_n(Q)$
tends to zero at fixed $Q$.

For a finite symmetry group $G$, the corresponding result
is~\cite{Kusuki}
\begin{equation}
	\label{eq:srre-finite}
	\lim_{n\to0^+}\bigl[S_n(r)-S_n\bigr]
	=\log\frac{d_r^2}{|G|},
\end{equation}
where $d_r$ is the dimension of the irreducible representation $r$
and $S_n$ is the unresolved entropy. For finite $G$, the limiting
weight of a fixed representation is $d_r^2/|G|$.\footnote{
	For noninvertible symmetries in two dimensions, the
	corresponding sector weights generally depend on the boundary
	conditions through quantum dimensions and fusion
	multiplicities~\cite{PhysRevLett.133.251602}.
	For a nonanomalous finite group $G$, imposing the same
	$G$-preserving boundary condition at both endpoints recovers
	the weight $d_r^2/|G|$.
}
For $U(1)$, the charge distribution broadens as $n^{-(d-1)/2}$,
so the probability of any fixed charge falls as $n^{(d-1)/2}$.
Its logarithm gives the leading term in \eqref{eq:srre-fixed}.

\subsection{Gapless modes and nonanalytic holonomy dependence}
\label{sec:srre-gapless}

The derivative expansion in \eqref{eq:srre-local} assumes that the
modes we integrate out have short correlation lengths compared with
the geometric length scales. If a mode becomes light, one can keep
it in the reduced theory and evaluate its contribution
separately~\cite{Benjamin_2024_03}.

Consider a massless complex scalar of unit charge. Near $\mu=0$ the
holonomy gives the lowest Matsubara mode a mass $m_\mu=2\pi|\mu|$
in the units of \eqref{eq:srre-chm}. The nonanalytic part of the
bulk coefficient follows from the flat-space determinant in
$D=d-1$ spatial dimensions,
\begin{equation}
\label{eq:srre-scalar-det}
 \Delta f(\mu)=-\int\frac{d^D p}{(2\pi)^D}
 \log\bigl(p^2+m_\mu^2\bigr),
\end{equation}
up to terms analytic in $\mu^2$. The functional integral over a
complex scalar gives the inverse determinant, hence the overall
minus sign and the absence of a factor of $1/2$.
Using zeta-function regularization, we have
\begin{equation}
\label{eq:srre-zeta}
 \int\frac{d^D p}{(2\pi)^D}\log(p^2+m^2)
 =-\left.\frac{d}{ds}
 \left[\frac{m^{D-2s}}{(4\pi)^{D/2}}
 \frac{\Gamma(s-D/2)}{\Gamma(s)}\right]\right|_{s=0}.
\end{equation}
For even $D$, $\Gamma(s-D/2)$ has a pole at $s=0$ that cancels the
zero of $1/\Gamma(s)$. The derivative of $m^{-2s}$ then gives a
logarithm. For odd $D$, only the derivative of $1/\Gamma(s)$
contributes. In terms of the holonomy, the nonanalytic part is
\begin{equation}
\label{eq:srre-nonanalytic}
 \Delta f_{\rm nonan}(\mu)=
 \begin{cases}
  \displaystyle \pi^{D/2}\Gamma(-D/2)\,|\mu|^D,
    & D\ \text{odd},\\[4pt]
  \displaystyle \frac{2(-1)^{D/2+1}\pi^{D/2}}{(D/2)!}\,
     |\mu|^D\log|\mu|,
    & D\ \text{even}.
 \end{cases}
\end{equation}
In $d=2$ the bulk coefficient has a cusp, $-2\pi|\mu|$. In $d=3$
the term $2\pi\mu^2\log|\mu|$ makes the bulk susceptibility
logarithmically divergent. For $d\geq4$ the nonanalytic term is
subleading to $\mu^2$ in the bulk. On the boundary, the corresponding
momentum integral is in $d-2$ dimensions. In $d=4$, for example, the
bulk term scales as $|\mu|^3$, while the boundary term scales as
$\mu^2\log|\mu|$.

At fixed nonzero $\mu$ near the origin, the mass induced by the
holonomy grows as $1/n$ in physical units. In the range
$|\mu|=O(\Lambda_n^{-1/2})$ relevant to the Gaussian integral,
however,
\begin{equation}
	\label{eq:srre-light-mass}
	m_\mu^{\rm phys}=\frac{2\pi|\mu|}{\beta}
	=O\!\left(\frac{n^{(d-3)/2}}{R\sqrt V}\right).
\end{equation}
For $d\geq4$ this mass vanishes as $n\to0^+$ at fixed spatial
cutoff. An expansion at fixed holonomy can therefore fail in the
region that dominates the Fourier integral. With Dirichlet boundary
conditions the spatial operator on the regulated ball has a positive
gap even at $\mu=0$. The exact charged moment is then analytic near
the origin for every $n>0$, although its high-temperature expansion
may not be uniform there.

In Section~\ref{S3} we evaluate the Fourier integral using the truncated
heat-kernel expansion. We retain the nonanalytic terms in the
one-sided expansion about $\mu=0$~\cite{Huang_2025_03}. To assess
the effect of the omitted terms, we compare with the exact spectrum
of the four-dimensional Dirichlet scalar. The calculation in
Appendix~\ref{AppendixD} gives
\begin{equation}
	\label{eq:srre-dirichlet-kappa}
	\kappa_n=\frac{V}{6\pi n^3}
	+\frac{A_b}{4\pi n^2}\log n+O(n^{-2}).
\end{equation}
The bulk term gives the same leading Gaussian normalization as
before. The boundary term now contributes at relative order
$n\log n$, changing the coefficient of $n\log n$ in
$S_n(Q)-S_n(\mu=0)$ from $\frac32$ in \eqref{eq:srre-fixed} to
$\frac32-\frac{3A_b}{4V}$. The truncated expansion also contains a
term proportional to $A_b \coth\rho_*|\mu|/n$. On the Gaussian scale this would
give a $\sqrt n$ correction at fixed geometry. This term is absent
from the exact entropy difference.

\section{Free fields in \texorpdfstring{$d=3,4,5,6$}{d = 3, 4, 5, 6}}
\label{S3}

For a free field, the dependence of the charged moment on the
holonomy follows from the spectrum on the thermal circle. The
boundary condition enters through the spatial spectrum. As in \cite{Huang_2025_03}, we first compute the charged moment and
then Fourier transform it to fixed charge. Here we impose a boundary
condition at finite hyperbolic radius $\rho_*$ and take $n\to0^+$
at fixed $\rho_*$ and $Q$. In particular, we keep the boundary terms
in the spatial heat trace.

For a Dirac fermion with mixed boundary conditions, the leading
boundary heat-kernel coefficient vanishes. This allows us to isolate
the contribution of $p(Q)$ to the order-$n$ term in
\eqref{eq:srre-fixed}.
For a complex scalar with Dirichlet or conformal Robin boundary
conditions, the lowest Matsubara frequency vanishes at $\mu=0$,
precisely where the Fourier integral is concentrated. In $d=4$ we
use the exact Dirichlet spectrum to determine which boundary terms
survive the projection.

\subsection{Thermal effective action from the heat kernel}
\label{sec:srre-heat}

We set the hyperbolic radius to one and use a time coordinate of
period $\beta=2\pi n$, so that
\begin{equation}
\label{eq:srre-unit-metric}
 ds^2=d\tau^2+d\rho^2+\sinh^2\!\rho\,d\Omega_{d-2}^2,
 \qquad \tau\sim\tau+2\pi n .
\end{equation}
Let $\mathsf f=0$ for the complex scalar and $\mathsf f=1$ for the
Dirac fermion. With $u=e^{2\pi i\mu}$, the second-order operator
entering the determinant is
\begin{equation}
\label{eq:srre-free-operator}
 \Delta=-\left(\partial_\tau+i\frac{\mu}{n}\right)^2
 +\Delta_{H^{d-1}}+m_c(1-\mathsf f),
 \qquad m_c=-\frac{(d-2)^2}{4}.
\end{equation}
For the scalar we have separated the conformal curvature coupling
$m_c$ from the spatial Laplacian. For the fermion we use the square
of the Dirac operator, including the curvature term in
$\Delta_{H^{d-1}}$. This determines the parity-even part of the
effective action.

The boundary conditions below are the same for every Matsubara
frequency. The heat trace therefore factorizes:
\begin{equation}
\label{eq:srre-heat-product}
 K_{S^1_\beta\times H^{d-1}}(t,\mu)
 =K_{S^1_\beta}(t,\mu)K_{H^{d-1}}(t)e^{-m_c(1-\mathsf f)t}.
\end{equation}
Poisson summation gives
\begin{equation}
\label{eq:srre-thermal-trace}
 K_{S^1_\beta}(t,\mu)
 =\sum_{\ell\in\mathbb Z}e^{-t(\ell+\mu+\mathsf f/2)^2/n^2}
 =\frac{2\pi n}{\sqrt{4\pi t}}\sum_{k\in\mathbb Z}
 e^{-\pi^2n^2k^2/t}e^{2\pi ik(\mu+\mathsf f/2)} .
\end{equation}
The half-integer shift implements the antiperiodic thermal boundary
condition for the fermion. The zero-winding $k=0$ term is independent of
$\mu$ and proportional to $n$. It cancels in both $\Phi_n(\mu)$ and
the R\'enyi entropy. Subtracting it, we obtain~\cite{Belin_2013_12}
\begin{equation}
\label{fe}
\begin{aligned}
 I_n(\mu)
 &=-\frac{(-1)^{\mathsf f}}{2}\int_0^\infty\frac{dt}{t}
 \left[K_{S^1_\beta}(t,\mu)-\frac{2\pi n}{\sqrt{4\pi t}}\right]
 K_{H^{d-1}}(t)e^{-m_c(1-\mathsf f)t}\\
 &=-\frac{(-1)^{\mathsf f}n\sqrt{\pi}}{2}
 \sum_{k\ne0}e^{2\pi ik(\mu+\mathsf f/2)}
 \int_0^\infty\frac{dt}{t^{3/2}}\,
 e^{-\pi^2n^2k^2/t-m_c(1-\mathsf f)t}K_{H^{d-1}}(t).
\end{aligned}
\end{equation}
The scalar trace counts two real components. For the fermion the
factor $1/2$ comes from squaring the Dirac operator.

The spatial heat trace has the small-$t$ expansion
\begin{equation}
\label{eq:srre-spatial-trace}
 K_{H^{d-1}}(t)\sim\sum_{p=0}^\infty a_p\,t^{(p-d+1)/2}.
\end{equation}
At fixed holonomy away from a zero Matsubara frequency, we insert
\eqref{eq:srre-spatial-trace} into \eqref{fe} and expand the factor
$e^{-m_c(1-\mathsf f)t}$. For $k\ne0$ and $p+2j<d$ we use
\begin{equation}
\label{eq:srre-proper-time}
 \int_0^\infty\frac{dt}{t}\,
 \frac{e^{-\pi^2n^2k^2/t}}{\sqrt{4\pi t}}\,t^{(p-d+1)/2+j}
 =\frac{\Gamma((d-p-2j)/2)}
 {2\sqrt{\pi}\,|\pi nk|^{d-p-2j}} .
\end{equation}
Pairing the windings $k$ and $-k$, define
\begin{equation}
 \mathcal L_s(w)=\operatorname{Li}_s(w)+\operatorname{Li}_s(w^{-1}),
 \qquad C_s(w)=\frac{\Gamma(s/2)}{2\pi^{s-1/2}}\mathcal L_s(w),
 \qquad w=(-1)^{\mathsf f}u .
\end{equation}
For $d\geq3$ the first three terms are
\begin{equation}
\label{Fheat}
\begin{aligned}
 (-1)^{\mathsf f}I_n(\mu)
 &=-\frac{a_0}{n^{d-1}}C_d(w)
   -\frac{a_1}{n^{d-2}}C_{d-1}(w)\\
 &\quad-\frac{a_2-m_c(1-\mathsf f)a_0}{n^{d-3}}C_{d-2}(w)
   +O\!\left(n^{4-d}(1+|\log n|)\right).
\end{aligned}
\end{equation}
The coefficients $a_0$ and $a_1$ determine the bulk and boundary
functions $f(u)$ and $g(u)$ in \eqref{eq:srre-intro-action}.
The error estimate is at
fixed $w\ne1$. For the scalar, $w=1$ at the center of the Fourier
interval in \eqref{eq:srre-fourier}. We return to this point in
Section~\ref{steepest}.

\paragraph{Boundary conditions.}
We use the inward unit normal $n^\mu$ and the convention for the
extrinsic curvature of \cite{Vassilevich_2003_10}, for which
$K=(d-2)\coth\rho_*$. The boundary conditions
are~\cite{Vassilevich_2003_10,Fursaev:2011zz}
\begin{equation}
\label{eq:srre-free-bc}
\begin{aligned}
 \text{Robin:}\quad &(\nabla_n+S)\phi=0,
   \qquad S=-\frac{d-2}{2(d-1)}K,\\
 \text{Dirichlet:}\quad &\phi=0,\\
 \text{Mixed:}\quad &\Pi_-\psi=0,\qquad
 (\nabla_n+S)\Pi_+\psi=0,\qquad S=-\frac K2\Pi_+ .
\end{aligned}
\end{equation}
Here $\nabla_n=n^\mu\nabla_\mu$. The Robin coefficient and the spinor
projectors are those of the original $d$-dimensional theory. In
$d=2$ the scalar Robin condition reduces to the Neumann condition.
For Robin data the full spatial operator $\Delta_{H^{d-1}}+m_c$ can
have negative eigenvalues. The local coefficients below are still
well defined, but a thermal interpretation requires a separate
treatment of any unstable modes.

In even $d$, $\Pi_\pm=(1\pm i\gamma_*\gamma^n)/2$, where
$\gamma^n=n_\mu\gamma^\mu$ and $\gamma_*$ is the chirality matrix.
In odd $d$ we double the spinor representation~\cite{PhysRevD.108.085015}
and take
\begin{equation}
\label{eq:srre-doubled}
 \Gamma^\mu=\gamma^\mu\otimes\sigma^2,\qquad
 \Gamma_*=\mathbf 1\otimes\sigma^1,\qquad
 \Pi_\pm=\tfrac12(1\pm i\Gamma_*\Gamma^n).
\end{equation}
The spin multiplicity is then $s=2^{\lfloor(d+1)/2\rfloor}$ in both
cases. All odd-dimensional fermion results below refer to this
parity-invariant theory. The projectors commute with the gamma matrix
along the thermal circle, as required for \eqref{eq:srre-heat-product}.

\paragraph{Spatial heat-kernel coefficients.}
Let $\Sigma$ be the regulated hyperbolic ball. Write $D=d-1$ and
$\mathcal N_D=(4\pi)^{-D/2}$, and use the invariant measures on
$\Sigma$ and $\partial\Sigma$. For the complex scalar the first three
coefficients are~\cite{Vassilevich_2003_10,Fursaev:2011zz}
\begin{equation}
\label{eq:srre-scalar-coeff}
\begin{aligned}
 a_0&=2\mathcal N_D\int_\Sigma 1,\qquad
 a_1=\pm\tfrac12\mathcal N_{D-1}\int_{\partial\Sigma}1,\\
 a_2&=\frac{\mathcal N_D}{3}\left[
 \int_\Sigma\mathcal R+\int_{\partial\Sigma}(2K+12S)\right].
\end{aligned}
\end{equation}
The upper sign denotes Robin and the lower sign Dirichlet throughout
this section. For Dirichlet conditions we set $S=0$. The curvature
coupling $m_c$ is already included in \eqref{eq:srre-heat-product}.

For mixed boundary conditions the area coefficient is proportional to
$\operatorname{tr}(\Pi_+-\Pi_-)$. It vanishes because the two
projectors have equal rank. The boundary term in $a_2$ survives:
$\operatorname{tr}(2K+12S)=-sK$. Using
$\Delta_{H^{d-1}}=-\nabla^2+\mathcal R/4$ for the fermion, we find
\begin{equation}
\label{eq:srre-dirac-coeff}
 a_0=s\mathcal N_D\int_\Sigma 1,\quad a_1=0,\quad
 a_2=-\frac{s\mathcal N_D}{12}
 \left[\int_\Sigma\mathcal R+2\int_{\partial\Sigma}K\right].
\end{equation}
For the metric \eqref{eq:srre-unit-metric}, $\mathcal R=-(d-1)(d-2)$ and
$\int_{\partial\Sigma}K=(d-2)\mathcal A_b$, where
\begin{equation}
\label{eq:srre-cutoff}
\begin{aligned}
 V&=\Omega_{d-2}\int_0^{\rho_*}\sinh^{d-2}\!\rho\,d\rho
 \sim\frac{\operatorname{Area}(\partial A)}{(d-2)\epsilon^{d-2}},\\
 A_b&=\Omega_{d-2}\sinh^{d-2}\!\rho_*
 \sim\frac{\operatorname{Area}(\partial A)}{\epsilon^{d-2}},
 \qquad \mathcal A_b\equiv A_b\coth\rho_* .
\end{aligned}
\end{equation}
Here $\Omega_{d-2}$ is the area of the unit $(d-2)$-sphere. The
asymptotic relations hold for $d\geq3$ as $\epsilon\to0$. We keep
the exact $V$, $A_b$ and $\mathcal A_b$ in the small-$n$ expansion.

Substituting the Robin condition into \eqref{eq:srre-scalar-coeff} gives
\begin{equation}
\label{eq:srre-robin}
\begin{aligned}
 a_0&=2\mathcal N_D V,\qquad a_1=\tfrac12\mathcal N_{D-1}A_b,\\
 a_2&=-\frac{(d-2)\mathcal N_D}{3}
 \left[(d-1)V+\frac{2(2d-5)}{d-1}\mathcal A_b\right].
\end{aligned}
\end{equation}
For Dirichlet conditions we obtain
\begin{equation}
\label{eq:srre-dirichlet}
\begin{aligned}
 a_0&=2\mathcal N_D V,\qquad a_1=-\tfrac12\mathcal N_{D-1}A_b,\\
 a_2&=-\frac{(d-2)\mathcal N_D}{3}
 \bigl[(d-1)V-2\mathcal A_b\bigr].
\end{aligned}
\end{equation}
For an interval in $d=2$ each endpoint contributes $\pm1/2$, giving
\begin{equation}
\label{eq:srre-scalar-trace-2d}
 K_{H^1}(t)\sim\frac{2\rho_*}{\sqrt{\pi t}}\pm1 .
\end{equation}
For the fermion, \eqref{eq:srre-dirac-coeff} gives
\begin{equation}
\label{eq:srre-mixed}
 a_0=s\mathcal N_D V,\qquad a_1=0,\qquad
 a_2=\frac{s(d-2)\mathcal N_D}{12}
 \bigl[(d-1)V-2\mathcal A_b\bigr].
\end{equation}
In $d=2$ the endpoint terms cancel and
\begin{equation}
\label{eq:srre-dirac-trace-2d}
 K_{H^1}(t)\sim\frac{2\rho_*}{\sqrt{\pi t}} .
\end{equation}

\subsection{Fourier projection and endpoint asymptotics}
\label{steepest}

The expansion in \eqref{Fheat} is taken at fixed $\mu$.
The Fourier integral, on the other hand, samples a range of $\mu$
that shrinks with $n$. To see why the order of these two operations
matters, consider first the interval in two dimensions.

\paragraph{An interval in two dimensions.}
In this paragraph we take $V=2\rho_*\to\infty$ at fixed $n$.
For $\mu$ in the interior of the indicated intervals, the leading
actions are~\cite{Huang_2025_03,Belin_2013_12}
\begin{equation}
\label{two-dimensionalfreeenergy}
\begin{aligned}
 I_{n,\mathrm{s}}(\mu)
 &=-\frac Vn\left(\mu^2-\mu+\frac16\right)+O(1),
 &&0<\mu<1,\\
 I_{n,\mathrm{f}}(\mu)
 &=\frac Vn\left(\mu^2-\frac1{12}\right)+O(1),
 &&-\tfrac12<\mu<\tfrac12 .
\end{aligned}
\end{equation}
The stationary points of $-I_n(\mu)-2\pi i\mu Q$ at this order are
\begin{equation}
\label{eq:srre-2d-saddles}
 \mu_*^{\mathrm{s}}=\frac12+\frac{i\pi nQ}{V},
 \qquad \mu_*^{\mathrm{f}}=-\frac{i\pi nQ}{V}.
\end{equation}
The two quadratic terms have opposite signs. The steepest descent
paths through these points are therefore~\cite{Fedoryuk1989}
\begin{equation}
\label{eq:srre-2d-contours}
 \mu^{\mathrm{s}}(t)=\mu_*^{\mathrm{s}}+it,\qquad
 \mu^{\mathrm{f}}(t)=\mu_*^{\mathrm{f}}+t,\qquad t\in\mathbb R .
\end{equation}
For the scalar the real part of the exponent on the original contour
is smallest at $\mu=1/2$ and largest at $\mu=0,1$. The two endpoints
represent the same holonomy. Their contributions would be missed by
integrating only along the vertical path through $\mu_*^{\mathrm{s}}$.
In fact, the leading action in \eqref{two-dimensionalfreeenergy} varies by order one
within a distance $n/V$ of either endpoint. Appendix~\ref{two-dimensional} shows that
the finite-volume determinant is needed even for the normalization
of the Dirichlet result.

For the fermion the Gaussian is centered at $\mu=0$. At finite
volume we may shift the interior of the contour according to
\begin{equation}
\label{eq:srre-fermion-contour}
 \left[-\tfrac12+\varepsilon,\tfrac12-\varepsilon\right]
 \ \longrightarrow\
 \left[-\tfrac12+\varepsilon,\tfrac12-\varepsilon\right]
 -\frac{i\pi nQ}{V},
 \qquad 0<\varepsilon<\tfrac12 .
\end{equation}
At fixed $\varepsilon$ and $Q$ the two vertical segments and the
omitted neighborhoods of $\pm1/2$ are exponentially suppressed
relative to the saddle. With the normalization fixed by the exact
determinant for mixed boundary conditions in Appendix~\ref{two-dimensionalf}, the
Gaussian integral gives
\begin{equation}
\label{eq:srre-2d-fermion-moment}
 Z_n(Q)\sim\sqrt{\frac{\pi n}{V}}\,
 \exp\!\left(\frac{V}{12n}-\frac{\pi^2nQ^2}{V}\right),
 \qquad Q\in\mathbb Z+\tfrac12 .
\end{equation}
The term proportional to $Q^2$ is linear in $n$ in $\log Z_n(Q)$
and cancels in $\log Z_n(Q)-n\log Z_1(Q)$. Thus
\begin{equation}
\label{eq:srre-2d-fermion-entropy}
 S_n(Q)=\frac V{12}\left(1+\frac1n\right)
 +\frac12\log\frac{\pi}{V}+\frac{\log n}{2(1-n)}
 +O(e^{-c_n V}),
\end{equation}
where $c_n>0$ at fixed $n$. The exact expression in Appendix~\ref{two-dimensionalf}
is independent of $Q$ at any $V$~\cite{Gaur_2024_09}.

\paragraph{Scalar projection in higher dimensions.}
For integer $Q$ we can work on $[0,1]$ and approach the two endpoints
from the interior~\cite{Huang_2025_03}. We introduce a holonomy
cutoff $\varepsilon$, independent of the spatial cutoff $\epsilon$ in
\eqref{eq:srre-cutoff},
and define
\begin{equation}
\label{scalar-fourier-cutoff}
 Z_{n,\varepsilon}(Q)=\int_\varepsilon^{1-\varepsilon}
 d\mu\,Z_n(\mu)e^{-2\pi i\mu Q}.
\end{equation}
We take $\varepsilon\to0^+$ at fixed $n$ whenever the limit exists.
The Neumann zero mode in $d=2$ gives an example where it does not
(Appendix~\ref{regofzero}). In $d=3$ the bulk term $\mu^2\log|\mu|$ has a divergent
second derivative at the origin, so \eqref{eq:srre-taylor} fails.
In addition, the $\mathcal L_1$
term in the truncated Dirichlet action can make the projected
integral divergent. We restrict the scalar calculation below to
$d\geq4$.

For $d\geq4$ the three terms displayed in \eqref{Fheat} give
a convergent Fourier integral. We denote quantities computed with
these terms alone by a superscript $\mathrm{tr}$. Let
$\kappa_n^{(0)}=V\chi_f/(2\pi n)^{d-1}$ be the bulk contribution to
$\kappa_n$. Combining the two endpoints and factoring out the bulk
Gaussian, we obtain
\begin{equation}
\label{eq:srre-folded}
\begin{aligned}
 P_n^{\mathrm{tr}}(Q)
 &=2\int_0^{1/2}d\mu\,e^{-\kappa_n^{(0)}\mu^2/2}
 \cos(2\pi Q\mu)\\
 &\quad\times\exp\!\left[-I_n^{\mathrm{tr}}(\mu)
 +I_n^{\mathrm{tr}}(0)+\tfrac12\kappa_n^{(0)}\mu^2\right].
\end{aligned}
\end{equation}
For real $Q$ this is the interpolation defined by the symmetric
Fourier interval in \eqref{eq:srre-fourier}. We expand the second
line for
$\mu>0$ on the scale $\mu=O(\Lambda_n^{-1/2})$, where
$\Lambda_n=V/n^{d-1}$. The integrals of the expanded terms reduce to
\begin{equation}
\label{hadamard-moments}
\begin{aligned}
 \int_0^\infty d\mu\,\mu^p e^{-a\mu^2}
 &=\frac{\Gamma((p+1)/2)}{2a^{(p+1)/2}},\\
 \int_0^\infty d\mu\,\mu^p\log\mu\,e^{-a\mu^2}
 &=\frac{\partial}{\partial p}
 \left[\frac{\Gamma((p+1)/2)}{2a^{(p+1)/2}}\right],
 \qquad a>0,\quad p>-1 .
\end{aligned}
\end{equation}
Extending the upper limit to infinity requires suppression outside
the central region. To identify a coefficient with that of the
exact projection, the integrated error from the omitted terms must
also be smaller than that coefficient's contribution. For the charge
curvature the same estimate is needed with weights $\mu$ and $\mu^2$.

In $d=4$ the boundary part of the truncated scalar action is
\begin{equation}
\label{hadamard-four-dimensional-boundary}
\begin{aligned}
 I_{n,\mathrm{bdy}}^{\mathrm{tr}}(\mu)
 -I_{n,\mathrm{bdy}}^{\mathrm{tr}}(0)
 =\pm\bigg\{&
 \frac{\mathcal A_b}{6\pi n}(\mu^2-|\mu|)\\
 &-\frac{A_b\mu^2}{8\pi n^2}
 \left[\log(2\pi|\mu|)-\frac32\right]
 +O\!\left(\frac{A_b\mu^4}{n^2}\right)\bigg\}.
\end{aligned}
\end{equation}
The cusp comes from $a_2$ and the logarithm from $a_1$.
At fixed $\mu$ the $a_2$ term carries one less power of $1/n$.
At $|\mu|\sim n^{3/2}/\sqrt V$, however, the cusp is of order
$\mathcal A_b\sqrt{n/V}$, whereas the logarithmic term is of order
$(A_b/V)n|\log n|$. The ordering of these two terms is reversed
inside the Fourier integral.

\subsection{Free-field results and boundary dependence}
\label{freefieldresult}

The shift of the Matsubara frequencies by half a period has a
simple consequence for the Fourier projection. To see this, we
compare the local expansion of $I_n(\mu)$ with the exact spectral
representation of $\Phi_n(\mu)$. Let $\omega_j^2$ denote the
eigenvalues of the spatial part of \eqref{eq:srre-free-operator}, including
the conformal shift for the scalar. We obtain the normalized moment
by evaluating the Matsubara product at each $\omega_j$ and dividing
by its value at $\mu=0$.

For the scalar, \eqref{Fheat} and the Matsubara product give
\begin{equation}
\label{eq:srre-scalar-action}
\begin{aligned}
 I_{n,\mathrm s}(\mu)
 &=-\frac{a_0 C_d(u)}{n^{d-1}}
   -\frac{a_1 C_{d-1}(u)}{n^{d-2}}
   -\frac{(a_2-m_c a_0)C_{d-2}(u)}{n^{d-3}}
   +R_{n,\mathrm s}(\mu),\\
 \log\Phi_{n,\mathrm s}(\mu)
 &=-\sum_j\log\!\left(1+
 \frac{\sin^2(\pi\mu)}{\sinh^2(\pi n\omega_j)}\right).
\end{aligned}
\end{equation}
For the fermion, $a_1=0$ and $u$ is replaced by $-u$. We find
\begin{equation}
\label{eq:srre-dirac-action}
\begin{aligned}
 I_{n,\mathrm f}(\mu)
 &=\frac{a_0 C_d(-u)}{n^{d-1}}
   +\frac{a_2 C_{d-2}(-u)}{n^{d-3}}+R_{n,\mathrm f}(\mu),\\
 \log\Phi_{n,\mathrm f}(\mu)
 &=\frac12\sum_j\log\!\left(1-
 \frac{\sin^2(\pi\mu)}{\cosh^2(\pi n\omega_j)}\right).
\end{aligned}
\end{equation}
At fixed nonsingular holonomy, both remainders are
$O(n^{4-d}(1+|\log n|))$. The second line of each equation is
exact on the real branch containing $\mu=0$.
The scalar sum counts each spatial mode of a complex scalar once
and assumes a strictly positive spectrum. The fermion sum counts
all spinor components of the squared operator.
For the scalar the factor
$1/\sinh^2(\pi n\omega_j)$ enhances the contribution of low
frequencies to the charge variance. For the fermion the corresponding
factor is bounded by one.

\paragraph{From the charge distribution to the entropy.}
To compare the two theories, write $\alpha=(d-1)/2$ and denote the
coefficients of the zero-holonomy action and the normalized weight by
\begin{equation}
\label{eq1}
\begin{aligned}
 \log Z_n(\mu=0)
 &=x_{1-d}n^{1-d}+x_{2-d}n^{2-d}+x_{3-d}n^{3-d}+\cdots,\\
 P_n(Q)
 &=n^\alpha\left[Y+y_{\alpha+1/2}\sqrt n
   +(y_{\alpha+1}+\widetilde y_{\alpha+1}\log n)n+\cdots\right],
 \qquad Y\equiv y_\alpha .
\end{aligned}
\end{equation}
Here and below we distinguish the scalar coefficients obtained from
\eqref{Fheat} from those of the exact trace by the superscript
$\mathrm{tr}$. The leading Gaussian gives
\begin{equation}
 Y=\sqrt{\frac{(2\pi)^d}{V\chi_f}},
 \qquad z_{d-1}=-\frac{(2\pi)^{d+1}}{V\chi_f}=-2\pi Y^2 ,
\end{equation}
where $z_{d-1}$ is the leading coefficient of
$\partial_Q^2\log Z_n(Q)$. With $b=y_{\alpha+1/2}/Y$,
$c=y_{\alpha+1}/Y$ and $\widetilde c=\widetilde y_{\alpha+1}/Y$,
\begin{equation}
\label{eq:srre-log-probability}
 \log P_n(Q)=\alpha\log n+\log Y+b\sqrt n
 +\left(c-\tfrac12 b^2+\widetilde c\log n\right)n+o(n).
\end{equation}
Substituting \eqref{eq:srre-log-probability} into \eqref{eq:srre-identity}, we find
\begin{equation}
\label{eq:srre-free-entropy}
\begin{aligned}
 S_n(Q)-S_n(\mu=0)
 &=\alpha\log n+\log Y+b\sqrt n
   +(\alpha+\widetilde c)n\log n\\
 &\quad+n\left[\log Y+c-\tfrac12 b^2-\log p(Q)\right]+o(n).
\end{aligned}
\end{equation}
All $x_j$ cancel, including the area term $x_{2-d}$. In contrast,
$p(Q)$ in \eqref{eq:srre-intro-weights} is the exact probability
at $n=1$ and cannot be read off
from the high-temperature coefficients. For the charge curvature
in \eqref{eq:srre-curvature}, we use
\begin{equation}
\label{eq4}
 \partial_Q^2\log Z_n(Q)=n^{d-1}\left[
 z_{d-1}+z_{d-1/2}\sqrt n+(z_d+\widetilde z_d\log n)n+o(n)\right].
\end{equation}
In applying \eqref{eq:srre-free-entropy} and \eqref{eq4} to the truncated
scalar action, the resulting coefficients refer only to that
approximation.

\paragraph{Dirac fermion.}
For any fixed $0<\delta<1/2$, the second line of
\eqref{eq:srre-dirac-action} admits a uniform Taylor
expansion for $|\mu|\leq\delta$, with quartic remainder
bounded by a constant times
$\mu^4\sum_j\cosh^{-2}(\pi n\omega_j)$. This sum equals
$\kappa_n/\pi^2$ and is of order $V/n^{d-1}$ by the leading bulk
heat coefficient. The inequality $\log(1-x)\leq-x$ also gives
$\log\Phi_{n,\mathrm f}(\mu)\leq
-\kappa_n\sin^2(\pi\mu)/(2\pi^2)$ on the Fourier interval.
These bounds justify the expansion \eqref{eq:srre-taylor} and the
Gaussian projection in \eqref{eq:srre-fourier}.

Since $a_1=0$, the boundary susceptibility $\chi_g$ vanishes.
Neither $P_n(Q)$ nor the charge curvature has a relative correction
of order $\sqrt n$, $n\log n$ or $n$. The first boundary
correction to $\kappa_n$ comes from $a_2$. For $|\mu|\leq\delta<1/2$, the fermionic Matsubara gap
ensures exponential suppression at large proper time even
after differentiation with respect to $\mu$, while Poisson
resummation gives exponential suppression at small proper
time after the zero-winding subtraction. The assumptions of
Section~\ref{sec:srre-saddle} are therefore satisfied, and
the high-temperature expansion can be differentiated
term by term through the $a_2$ contribution.
Differentiating \eqref{eq:srre-dirac-action} at $\mu=0$
and using \eqref{eq:srre-mixed}, we obtain
\begin{equation}
 \frac{\kappa_n}{\kappa_n^{(0)}}=1+B_d n^2+o(n^2),
 \qquad
 B_d=\frac{\pi^2}{6}
 \left(d-1-\frac{2\mathcal A_b}{V}\right)
 \frac{\eta(d-4)}{\eta(d-2)} ,
\end{equation}
where $\eta(s)=-\operatorname{Li}_s(-1)$ is the Dirichlet eta
function. Table~\ref{table2} lists the coefficients for
$d=3,4,5,6$.

\begin{table}[tbp]
\centering
\begingroup
\small
\setlength{\tabcolsep}{6pt}
\renewcommand{\arraystretch}{2.25}
\begin{tabular}{ccccc}
\hline
$d$ & $x_{1-d}$ & $x_{3-d}$ & $Y$ & $z_{d-1}$\\
\hline
$3$ & $\dfrac{3V\zeta(3)}{8\pi^3}$
 & $\dfrac{(V-\mathcal A_b)\log 2}{6\pi}$
 & $\dfrac{\pi}{\sqrt{V\log 2}}$
 & $-\dfrac{2\pi^3}{V\log 2}$\\
$4$ & $\dfrac{7V\zeta(4)}{16\pi^5}$
 & $\dfrac{(3V-2\mathcal A_b)\zeta(2)}{24\pi^3}$
 & $\dfrac{2\sqrt3\,\pi}{\sqrt V}$
 & $-\dfrac{24\pi^3}{V}$\\
$5$ & $\dfrac{45V\zeta(5)}{128\pi^6}$
 & $\dfrac{3(2V-\mathcal A_b)\zeta(3)}{32\pi^4}$
 & $\dfrac{4\pi^{5/2}}{3\sqrt{V\zeta(3)}}$
 & $-\dfrac{32\pi^6}{9V\zeta(3)}$\\
$6$ & $\dfrac{31V\zeta(6)}{64\pi^8}$
 & $\dfrac{7(5V-2\mathcal A_b)\zeta(4)}{96\pi^6}$
 & $\dfrac{12\sqrt5\,\pi^{3/2}}{\sqrt{7V}}$
 & $-\dfrac{1440\pi^4}{7V}$\\
\hline
\end{tabular}
\endgroup
\caption{Dirac fermion with mixed boundary conditions.
Here $x_{2-d}=0$ and $\mathcal A_b=A_b\coth\rho_*$.
In odd dimensions the spinor representation is doubled.}
\label{table2}
\end{table}

At fixed $Q$, the Gaussian exponent and the quartic term in the
action both contribute at relative order $n^{d-1}$. Only in $d=3$
do they enter at the same order as $B_d$. In that case
$\partial_\mu^4 I_n(0)\sim-2\pi V/n^2$. By \eqref{hadamard-moments},
the quartic term changes the Gaussian normalization by a relative
amount $-\partial_\mu^4 I_n(0)/[8(\kappa_n^{(0)})^2]$. The relative
correction to the curvature is four times as large. Combining these
terms gives
\begin{equation}
\begin{aligned}
 \frac{y_{\alpha+2}}{Y}
 &=-\frac{B_d}{2}
 +\delta_{d,3}\left(\frac{z_2 Q^2}{2}
 +\frac{\pi^3}{16V(\log 2)^2}\right),\\
 \frac{z_{d+1}}{z_{d-1}}
 &=-B_d+\delta_{d,3}\frac{\pi^3}{4V(\log 2)^2}.
\end{aligned}
\end{equation}
Thus the first boundary terms in $\log P_n(Q)$ and
$\partial_Q^2\log Z_n(Q)$ occur at orders $n^2$ and $n^{d+1}$,
respectively. The entropy difference can still depend on the
boundary at order $n$ through $-n\log p(Q)$.

\paragraph{Complex scalar.}
For $d\geq4$, Fourier projection of the three local terms in
\eqref{eq:srre-scalar-action} gives
\begin{equation}
\label{eq:srre-scalar-leading}
 Y=\sqrt{\frac{2^{d-3}\pi^{(3d-4)/2}}
 {\Gamma(d/2)\zeta(d-2)V}},
 \qquad z_{d-1}=-2\pi Y^2 .
\end{equation}
The corresponding leading terms at fixed $Q$ are
\begin{equation}
\label{eq:srre-scalar-leading-entropy}
\begin{aligned}
 S_n(Q)-S_n(\mu=0)
 &=\frac{d-1}{2}\log n+\log Y+O(\sqrt n),\\
 \partial_Q^2\log Z_n(Q)
 &=z_{d-1}n^{d-1}+O(n^{d-1/2}).
\end{aligned}
\end{equation}
As Table~\ref{table1} shows, changing from Robin to
Dirichlet reverses the sign of $x_{2-d}$ but leaves $Y$ and
$z_{d-1}$ unchanged. Applying these results to the exact trace
requires the estimates discussed in Section~\ref{steepest}.

\begin{table}[tbp]
\centering
\begingroup
\small
\setlength{\tabcolsep}{8pt}
\renewcommand{\arraystretch}{2.25}
\begin{tabular}{ccccc}
\hline
$d$ & $x_{1-d}$ & $x_{2-d}$ & $Y$ & $z_{d-1}$\\
\hline
$4$ & $\dfrac{V\zeta(4)}{4\pi^5}$
 & $\pm\dfrac{A_b\zeta(3)}{16\pi^3}$
 & $\dfrac{2\sqrt3\,\pi}{\sqrt V}$
 & $-\dfrac{24\pi^3}{V}$\\
$5$ & $\dfrac{3V\zeta(5)}{32\pi^6}$
 & $\pm\dfrac{A_b\zeta(4)}{16\pi^5}$
 & $\dfrac{4\pi^{5/2}}{\sqrt{3V\zeta(3)}}$
 & $-\dfrac{32\pi^6}{3V\zeta(3)}$\\
$6$ & $\dfrac{V\zeta(6)}{8\pi^8}$
 & $\pm\dfrac{3A_b\zeta(5)}{128\pi^6}$
 & $\dfrac{6\sqrt{10}\,\pi^{3/2}}{\sqrt V}$
 & $-\dfrac{720\pi^4}{V}$\\
\hline
\end{tabular}
\endgroup
\caption{Complex scalar in the truncated heat-kernel expansion.
The upper sign is for Robin and the lower sign for Dirichlet
boundary conditions. The Robin entries are local coefficients;
a thermal trace also requires a stable spectrum.}
\label{table1}
\end{table}

In $d=4$ the bulk Gaussian in \eqref{eq:srre-folded} has
$\kappa_n^{(0)}=V/(6\pi n^3)$. Inserting the cusp in
\eqref{hadamard-four-dimensional-boundary} into the Fourier integral and using
\eqref{hadamard-moments}, we find
\begin{equation}
\label{eq:srre-scalar-cusp}
 y_2^{\mathrm{tr}}=\pm\frac{2\mathcal A_b}{V},\qquad
 z_{7/2}^{\mathrm{tr}}=\mp\frac{8\sqrt3\,\pi^2\mathcal A_b}{V^{3/2}} .
\end{equation}
The logarithm in \eqref{hadamard-four-dimensional-boundary} gives
\begin{equation}
\label{hadamard-log-coefficients}
 \widetilde y_{5/2}^{\mathrm{tr}}=\pm\frac{9A_b}{8V}Y,\qquad
 \widetilde z_4^{\mathrm{tr}}=\mp\frac{54\pi^3 A_b}{V^2}.
\end{equation}

For Dirichlet boundary conditions the exact spectrum gives a different
answer. In the proper-time representation the lowest Matsubara mode
carries a factor $e^{-t\mu^2/n^2}$. At fixed nonzero $\mu$ this
suppresses large $t$. On the Fourier scale $\mu^2=O(n^3/V)$ the
same factor tends to one at each fixed $t$. In Appendix~\ref{AppendixD} we keep
the full spatial heat trace and obtain
\begin{equation}
 \kappa_n=\frac{V}{6\pi n^3}
          +\frac{A_b}{4\pi n^2}\log n+O(n^{-2}).
\end{equation}
The relative remainder $r_n(q)$ in the Gaussian projection satisfies
$\partial_q^k r_n(q)=O(n^2)$ for $k=0,1,2$, uniformly for bounded
$q=Q/\sqrt{\Lambda_n}$.
Expanding the Gaussian normalization and the charge curvature gives
\begin{equation}
\label{eq:srre-scalar-exact}
 y_2=z_{7/2}=0,\qquad
 \widetilde y_{5/2}=-\frac{3A_b}{4V}Y,\qquad
 \widetilde z_4=\frac{36\pi^3A_b}{V^2}.
\end{equation}
The $\sqrt n$ term in the entropy difference is absent. The first
boundary correction at fixed cutoff is instead
$-3A_b n\log n/(4V)$. Including the contribution from $1/(1-n)$,
we obtain
\begin{equation}
 S_n(Q)-S_n(\mu=0)=\frac32\log n+\frac12\log\frac{12\pi^2}{V}
 +\left(\frac32-\frac{3A_b}{4V}\right)n\log n+O(n).
\end{equation}
The coefficient of $n$ requires the full spectrum as well as $p(Q)$.

In $d=5,6$ the boundary function has a finite second derivative at
$\mu=0$. Within the truncation, $y_{\alpha+1/2}^{\mathrm{tr}}=
z_{d-1/2}^{\mathrm{tr}}=0$. The first boundary correction comes from
the quadratic term in $C_{d-1}(u)$. For example, in $d=6$,
\begin{equation}
\label{eq:srre-scalar-six}
 y_{7/2}^{\mathrm{tr}}
 =\mp\frac{405\sqrt5\,\zeta(3)A_b}{4\sqrt{2\pi}\,V^{3/2}},
 \qquad
 z_6^{\mathrm{tr}}=\pm\frac{12150\pi^2\zeta(3)A_b}{V^2}.
\end{equation}
Identifying these coefficients with those of the exact trace requires
control of the omitted modes on the Fourier scale.

For both fields the leading coefficients in the tables follow from
the bulk term in \eqref{Fheat}. Differentiating that term twice
with respect to $\mu$ gives
\begin{equation}
\label{eq:srre-free-chi}
 \chi_f=(-1)^{\mathsf f}\frac{2^{d+1}\pi^{3/2}a_0}{V}
 \Gamma(d/2)\operatorname{Li}_{d-2}\bigl((-1)^{\mathsf f}\bigr).
\end{equation}
Substituting this expression into \eqref{eq:srre-fixed} and
\eqref{eq:srre-curvature} reproduces $Y$ and $z_{d-1}$
in Tables~\ref{table2} and~\ref{table1}. For the
four-dimensional Dirichlet scalar the exact spectrum preserves both
coefficients, even though it changes the first boundary correction.
\FloatBarrier

\section{Holographic interpretation}
\label{S4}
For $d\geq3$, we consider a CFT with
an Einstein--Maxwell dual. Charge fluctuations on hyperbolic space
are then related to the electric response of a charged hyperbolic
black hole~\cite{Belin_2013_12,BaigueraEtAl2022}.
To compute the bulk susceptibility
$\chi_f$, it suffices to perturb the neutral black hole by an
infinitesimal chemical potential. The resulting flux fixes both
the leading width of the charge distribution and the constant
term in the fixed-charge entropy difference.

We work at the classical level in $d+1$ bulk dimensions, with
$d\geq3$, and take $n\to0^+$ at fixed $\rho_*$. Let
$I_n^{\rm BH}=-\log Z_n^{\rm BH}$ be the renormalized Euclidean
action of the homogeneous black hole evaluated over the regulated
hyperbolic volume $V$. We write
\begin{equation}
\label{eq:srre-holo-split}
 I_n(\mu)=I_n^{\rm BH}(\mu)+\Delta I_n(\mu),\qquad
 \Delta I_n(\mu)=O\!\left(\frac{A_b}{n^{d-2}}\right).
\end{equation}
The estimate in \eqref{eq:srre-holo-split} is an assumption
motivated by the high-temperature expansion~\cite{Kusuki,Agon2025}.
We assume the same bound on the first two derivatives of $\Delta I_n$
with respect to $\mu$ near the origin. 
In a description with an
end-of-the-world brane, $\Delta I_n$ includes both the brane action
and the effect of the brane on the bulk fields. We leave the brane
embedding and boundary conditions on the bulk fields unspecified.

\paragraph{Electric response of the black hole.}
We use the Lorentzian bulk action and metric
of refs.~\cite{Huang_2025_03,Belin_2013_12},
\begin{equation}
\label{eq:srre-holo-geometry}
\begin{aligned}
 I_{\rm bulk}^{\rm Lor}
 &=\int d^{d+1}x\,\sqrt{-g}\left[
 \frac{1}{2\ell_p^{d-1}}\left(\mathcal R+\frac{d(d-1)}{L^2}\right)
 -\frac{1}{4e^2}F_{ab}F^{ab}\right],\\
 ds^2&=-\frac{L^2}{R^2}h(r)\,dt^2+\frac{dr^2}{h(r)}
       +r^2dH_{d-1}^2,\qquad
 h(r)=\frac{r^2}{L^2}-1-\frac{m}{r^{d-2}}
      +\frac{q_{\rm BH}^2}{r^{2d-4}} .
\end{aligned}
\end{equation}
Here $dH_{d-1}^2$ has unit curvature radius, $L$ is the AdS radius,
$\ell_p^{d-1}=8\pi G_{d+1}$ and $e$ is the Maxwell coupling.
The parameters $m$ and $q_{\rm BH}$ determine the mass and charge
of the solution. We denote the outer horizon by $r_h$ and restore
the hyperbolic radius $R$ in the boundary metric.

The thermal trace contains $e^{-\beta(\hat H-\Phi\hat Q_A)}$, so the
holonomy in \eqref{eq:srre-intro-moments} corresponds to
$\beta\Phi=2\pi i\mu$, with $\beta=2\pi Rn$. In the convention $\Phi=A_t(r_h)-A_t(\infty)$, Gauss's law gives
$\langle Q\rangle_{\rm BH}$ as the integral of $\sqrt{-g}\,F^{rt}/e^2$
over the regulated hyperbolic slice at fixed $t$ and $r$.
Solving the Maxwell equation with $A_t(r_h)=0$ for regularity
at the Euclidean horizon, we obtain
\begin{equation}
\label{eq:srre-holo-flux}
\begin{aligned}
 A_t(r)&=\Phi\left[\left(\frac{r_h}{r}\right)^{d-2}-1\right],\\
 \langle Q\rangle_{\rm BH}
 &=-\frac{VR}{Le^2}\,r^{d-1}\partial_r A_t
 =\frac{(d-2)VR}{Le^2}\,r_h^{d-2}\Phi
 =i\,\frac{(d-2)V}{nLe^2}\,r_h^{d-2}\mu .
\end{aligned}
\end{equation}
The flux is independent of $r$. For real $\mu$ the mean charge
in \eqref{eq:srre-holo-flux} is the analytic continuation of the
thermodynamic charge to imaginary $\Phi$.

At fixed temperature $r_h$ is even in $\Phi$. Its variation therefore
drops out of the linear response. At $\Phi=0$ the temperature
condition $T=Lh'(r_h)/(4\pi R)$ gives
\begin{equation}
\label{eq:srre-holo-neutral}
 \frac{r_0}{L}\equiv\left.\frac{r_h}{L}\right|_{\Phi=0}
 =\frac{1+\sqrt{1+d(d-2)n^2}}{dn}
 =\frac{2}{dn}\left[1+\frac{d(d-2)}4 n^2+O(n^4)\right].
\end{equation}
Since $\partial_\mu\log Z_n^{\rm BH}=2\pi i\langle Q\rangle_{\rm BH}$,
we obtain
\begin{equation}
\label{eq:srre-holo-response}
 \kappa_n^{\rm BH}
 =-2\pi i\left.\partial_\mu\langle Q\rangle_{\rm BH}\right|_{\mu=0}
 =\frac{2\pi(d-2)V}{nLe^2}\,r_0^{d-2}.
\end{equation}
Comparing with \eqref{eq:srre-kappa} fixes the bulk susceptibility:
\begin{equation}
\label{eq:srre-holo-chi}
 \chi_f=(2\pi)^d(d-2)\left(\frac{2}{d}\right)^{d-2}
          \frac{L^{d-3}}{e^2}.
\end{equation}
The curvature of hyperbolic space first corrects
$\kappa_n^{\rm BH}$ at relative order $n^2$. The physical boundary
can affect $\kappa_n$ one order earlier, at relative order $n$.

\paragraph{Holonomy dependence.}
For comparison with the full grand potential of \cite{Huang_2025_03}, set
$\lambda=(d-2)\ell_p^{d-1}/[(d-1)L^2e^2]$.
The Einstein equations give
$q_{\rm BH}^2/r_h^{2d-4}=\lambda(R\Phi)^2$.
Solving the temperature condition on the branch connected to
the neutral black hole gives
\begin{equation}
\label{eq:srre-holo-radius}
 x_n(\mu)\equiv\frac{nr_h}{L}
 =\frac{1+\sqrt{1+d(d-2)(n^2-\lambda\mu^2)}}{d},
 \qquad x(\mu)=\lim_{n\to0^+}x_n(\mu).
\end{equation}
We can now integrate
$\partial_\mu\log Z_n^{\rm BH}=2\pi i\langle Q\rangle_{\rm BH}$
using \eqref{eq:srre-holo-flux}. The neutral black hole fixes the
integration constant at leading order through its thermal entropy,
\begin{equation}
 (1-n\partial_n)\log Z_n^{\rm BH}(\mu=0)
 =2\pi V\left(\frac{r_0}{\ell_p}\right)^{d-1}.
\end{equation}
Using $d\,x^2-2x=-(d-2)\lambda\mu^2$, we find near $\mu=0$
\begin{equation}
\label{eq:srre-holo-f}
\begin{aligned}
 \log Z_n(\mu)
 &=\frac{V}{(2\pi n)^{d-1}}f(e^{2\pi i\mu})+O(n^{2-d}),\\
 \frac{f(e^{2\pi i\mu})}{(2\pi)^{d-1}}
 &=\pi\left(\frac{L}{\ell_p}\right)^{d-1}
   x(\mu)^{d-2}\bigl[x(\mu)^2-\lambda\mu^2\bigr].
\end{aligned}
\end{equation}
At $\mu=0$ this gives
$\log Z_n(\mu=0)=\pi(2/d)^d(L/\ell_p)^{d-1}\Lambda_n+O(n^{2-d})$.
The quadratic term reproduces \eqref{eq:srre-holo-chi}.

\paragraph{Projection to fixed charge.}
The black hole branch in \eqref{eq:srre-holo-radius} describes a
neighborhood of $\mu=0$. By itself it does not reproduce the
transformation of the full trace under $\mu\to\mu+1$ in
\eqref{eq:srre-phase}. We assume the bounds of
Section~\ref{sec:srre-saddle} for the full charged moment, including
exponential suppression away from the origin. The central region
$Q=O(\sqrt{\Lambda_n})$ then has the Gaussian profile
\eqref{eq:srre-fourier} with variance
$\kappa_n/(4\pi^2)$, where $\kappa_n=\kappa_n^{\rm BH}[1+O(n)]$.

For fixed $Q$ the Gaussian exponent is $O(n^{d-1})$. The leading
sector weight is therefore set by the normalization of the
Gaussian. In the notation of Section~\ref{S3},
\begin{equation}
\label{eq:srre-holo-weight}
 P_n(Q)=Y\,n^{(d-1)/2}\bigl[1+O(n)\bigr],\qquad
 Y^2=\frac{(2\pi)^d}{V\chi_f}
 =\frac{d^{d-2}e^2}{2^{d-2}(d-2)L^{d-3}V}.
\end{equation}
The unnormalized moment is $Z_n(Q)=Z_n(\mu=0)P_n(Q)$. The
boundary free energy at zero holonomy contributes to the first
factor and cancels from the second. Using \eqref{eq:srre-errors}
to control the two charge derivatives gives
\begin{equation}
\label{eq:srre-holo-curvature}
 \partial_Q^2\log Z_n(Q)
 =-\frac{4\pi^2}{\kappa_n}+O(\Lambda_n^{-2})
 =-2\pi Y^2 n^{d-1}+O(n^d).
\end{equation}

The leading curvature also follows from the Legendre transform of
the black hole grand potential. At the stationary point
$\langle Q\rangle_{\rm BH}(\mu_*)=Q$, the derivative of
$\log Z_n^{\rm BH}(\mu_*)-2\pi i\mu_*Q$ with respect to $Q$ is
$-2\pi i\mu_*$. At fixed $Q$, \eqref{eq:srre-holo-flux} gives
$\mu_*=O(n^{d-1})$, so \eqref{eq:srre-holo-radius} implies
$r_h(\mu_*)/r_0=1+O(n^{2d-2})$. Hence
\begin{equation}
\label{eq:srre-holo-legendre}
 -2\pi i\,\partial_Q\mu_*
 =-\frac{2\pi nLe^2}{(d-2)V r_0^{d-2}}
   \bigl[1+O(n^{2d-2})\bigr]
 =-2\pi Y^2n^{d-1}+O(n^{d+1}).
\end{equation}
The homogeneous black hole therefore gives no term of order $n^d$.
If the boundary admits the expansion in \eqref{eq:srre-kappa},
the term of this order in \eqref{eq:srre-holo-curvature} is
$4\pi^2Y^2 A_b\chi_g\,n^d/(V\chi_f)$. Determining its coefficient
requires the response of the physical boundary to the holonomy.

The Legendre transform gives the value of the exponent at the
saddle. The integral over fluctuations of $\mu$ supplies the
prefactor in \eqref{eq:srre-holo-weight}. Its logarithm gives
the first two terms in the entropy difference. For fixed $Q$
with $p(Q)>0$, \eqref{eq:srre-identity} yields
\begin{equation}
\label{eq:srre-holo-entropy}
 S_n(Q)-S_n(\mu=0)
 =\frac{d-1}{2}\log n+\log Y
  +\frac{d-1}{2}\,n\log n+O(n).
\end{equation}
At fixed geometry and charge normalization, the constant depends
on the Maxwell coupling through $L^{d-3}/e^2$ and is independent
of both $Q$ and the boundary condition. The coefficient of $n$
also requires $\chi_g$ and the sector probability $p(Q)$ at $n=1$.
Neither is fixed by the high-temperature bulk saddle.

\section{Conclusion and Discussion}
\label{S5}

We used the CHM map to study how a $U(1)$-preserving boundary
condition at the entangling surface affects the symmetry-resolved
R\'enyi entropy of a ball. At fixed cutoff the high-temperature
expansion on hyperbolic space separates the bulk and boundary
contributions by one power of $n$. Fourier projection of the
normalized charged moments gives a Gaussian near the center of the
charge distribution. Its width grows as $n^{-(d-1)/2}$ with a
prefactor fixed by the bulk susceptibility. This explains both the
universal $\frac{d-1}{2}\log n$ term and the boundary-independent
constant in $S_n(Q)-S_n(\mu=0)$ at fixed $Q$. Under the assumptions
of Section~\ref{sec:srre-saddle}, boundary dependence can first enter at order $n$
through the boundary susceptibility $\chi_g$ and the sector probability
$p(Q)$ in the original state. We checked these predictions for free
Dirac fermions in $d=3,4,5,6$.

\paragraph{Boundary prescriptions and limits.}
The separation of bulk and boundary terms relies on the small-$n$
limit. On the hyperbolic ball, $A_b/V\to d-2$ as the radial cutoff
is removed. The large-volume calculation of \cite{Huang_2025_03}
and the replica heat-kernel calculation of \cite{Jing:2025pqw}
both use prescriptions without the physical boundary imposed here.
On the replica cone the entangling surface is a
codimension-two defect~\cite{BianchiEtAl2016} with its own heat-kernel
coefficients~\cite{Fursaev:1994in,Fursaev:2013fta}. Setting $\mu=0$ removes the
holonomy twist and leaves the conical singularity for $n\ne1$.
At $\mu=0$ and $n=1$ both are absent, while our physical boundary
remains part of the definition of the subsystem.

At large regulated volume and high temperature ($\beta/R\ll1$),
the two prescriptions can still give the same leading bulk
free-energy density, provided that charge and volume are normalized
in the same way. For the leading results at fixed charge to agree,
corrections due to the boundary, spatial curvature and the omitted
modes must remain small over the entire range of holonomies that
dominates the Fourier integral.

\paragraph{Holography and extensions.}
The black hole calculation in Section~\ref{S4} leaves the boundary
susceptibility $\chi_g$ undetermined. To compute it, one could
introduce an end-of-the-world brane~\cite{Kusuki_2023_01,
Takayanagi2011,FujitaTakayanagiTonni2011} that intersects the
black hole horizon. Consistent boundary conditions for the metric
and gauge field may require additional matter on the
brane~\cite{Kanda:2023zse}. The quadratic dependence of the
boundary action on the holonomy would then determine $\chi_g$.

It would also be interesting to understand how far equipartition
extends as we increase the charge. Once $Q$ becomes comparable
to the width of the thermal charge distribution, the entropy
probes the large-charge tail of $p(Q)$ at $n=1$. This regime
may be accessible through the large-charge expansion
of~\cite{Watanabe_2025_06}.

For boundaries that break $U(1)$, one can study the effect of
the boundary on entanglement asymmetry~\cite{Ares_2023_04,
Kusuki:2024gss,Fossati:2024ekt}. Another question is how the
choice of boundary condition at the entangling surface is encoded
in the monodromy defect~\cite{Bianchi:2021snj,Giombi:2021uae,
Copetti:2026ncv}. In supersymmetric theories, the constraints
on chemical potentials raise the question of which combinations
of charges can be fixed independently.

\acknowledgments
We thank Yuanzhu Huang, Yuya Kusuki, and the members of our group at Fudan University for useful discussions. This work was supported by NSFC Grant No. 12375063 and the Shanghai Oriental Talents Program.
The authors used ChatGPT to assist with the calculations in Appendix~\ref{AppendixD} and the language editing of the manuscript.

\appendix

\section{Two-dimensional free fields in the large-volume limit}
\label{two-dimensional}

Charged moments for a free Dirac fermion and a complex scalar in
two dimensions were computed in \cite{Murciano:2020vgh}.
Here the boundary condition determines which modes remain light
in the region of holonomy that dominates the charge
projection. The Dirichlet scalar has a gap of order $1/V$, whereas
the Neumann scalar has a spatial zero mode even at finite $V$.
The Dirac fermion considered below also has a zero mode, but its
two states give a finite trace and shift the charge lattice by
half a unit.

In units of the hyperbolic radius, the interval geometry of
Section~\ref{steepest} is
\begin{equation}
\label{eq:ann-strip}
 ds^2=d\tau^2+d\rho^2,\qquad
 \tau\sim\tau+2\pi n,\qquad
 -\rho_*\leq\rho\leq\rho_*,\qquad V=2\rho_* .
\end{equation}
For an interval of radius $R$ in flat space,
$\rho_*\simeq\log(2R/\epsilon)$, where $\epsilon$ is the spatial
cutoff~\cite{Ohmori_2015_04,Kusuki,Casini_2011_05}.
We keep $n>0$ fixed and take $V\to\infty$. This differs from the
small-$n$ limit at fixed geometry in the main text: here the
$n=1$ moment also admits a large-volume expansion. We write
\begin{equation}
\label{eq:ann-conventions}
 h=\frac{n}{V},\qquad
 \tau_{\rm o}=i\pi h,\qquad
 q_{\rm o}=e^{2\pi i\tau_{\rm o}}=e^{-2\pi^2h},\qquad
 u=e^{2\pi i\mu}.
\end{equation}
The subscript $\rm o$ refers to the open channel. Entropy formulas
are given for fixed $n\ne1$, with $n=1$ understood by continuity.

\subsection{Free complex scalar}
\label{sec:ann-scalar}

We impose either $\phi=0$ or $\partial_\rho\phi=0$ at both ends.
Both conditions set the normal component of the $U(1)$ current
$i(\bar\phi\,\partial_\rho\phi-\phi\,\partial_\rho\bar\phi)$ to
zero. The nonzero spatial frequencies are the same in the two
cases, $\omega_m=\pi m/V$ with $m=1,2,\ldots$~\cite{Vassilevich_2003_10}.
Only the Neumann spectrum includes $m=0$.

For each $m\geq1$ the holonomy shifts the Matsubara frequencies to
$(k+\mu)/n$, $k\in\mathbb Z$~\cite{Belin_2013_12}. Performing the
Matsubara product, or equivalently tracing over the oscillators of
charges $\pm1$, gives the Dirichlet moment
\begin{equation}
\label{eq:ann-dir-product}
 Z_n^{\rm D}(\mu)=q_{\rm o}^{-1/12}
 \prod_{m=1}^{\infty}
 \frac{1}{(1-uq_{\rm o}^m)(1-u^{-1}q_{\rm o}^m)} .
\end{equation}
We have retained the Casimir energy $-\pi/(12V)$ to facilitate
the comparison of channels. It cancels from the normalized moments
and the R\'enyi entropies. The Neumann zero mode contributes the
inverse determinant of the twisted Laplacian on the thermal circle,
\begin{equation}
\label{eq:ann-neumann}
 Z_n^{\rm N}(\mu)=\frac{Z_n^{\rm D}(\mu)}{4\sin^2(\pi\mu)},
 \qquad 0<\mu<1 .
\end{equation}
Since $Z_n^{\rm D}(\mu=0)$ is finite and nonzero, the Neumann
moment has a double pole at the endpoints. We return to its
physical origin in Appendix~\ref{regofzero}.

\paragraph{The width of the Dirichlet peak.}
The modular transformation derived in Appendix~\ref{AppendixC}
rewrites \eqref{eq:ann-dir-product} as
\begin{equation}
\label{eq:ann-dir-dual}
\begin{aligned}
 Z_n^{\rm D}(\mu)
 &=e^{(1/6+\mu^2)/h}\,
   \frac{\sin(\pi\mu)}{\sinh(\mu/h)}\,\mathcal P_h(\mu),\\
 \mathcal P_h(\mu)
 &=\prod_{m=1}^\infty
 \frac{1}{(1-e^{-2(m-\mu)/h})(1-e^{-2(m+\mu)/h})}.
\end{aligned}
\end{equation}
By periodicity and charge conjugation it suffices to consider
$0\leq\mu\leq1/2$. On this interval
$\mathcal P_h(\mu)=1+O(e^{-1/h})$ uniformly. At the origin the
zeros of the sine and the hyperbolic sine cancel, leaving
\begin{equation}
\label{eq:ann-dir-zero}
 Z_n^{\rm D}(\mu=0)=\pi h\,e^{1/(6h)}
 \prod_{m=1}^{\infty}(1-e^{-2m/h})^{-2}.
\end{equation}
Writing $\Phi_n^{\rm D}(\mu)=Z_n^{\rm D}(\mu)/Z_n^{\rm D}(\mu=0)$
and setting $x=\mu/h$, we find
\begin{equation}
\label{eq:ann-scaling}
 \Phi_n^{\rm D}(hx)
 =\frac{x}{\sinh x}\,e^{h x^2}
 \frac{\sin(\pi h x)}{\pi h x}
 \frac{\mathcal P_h(hx)}{\mathcal P_h(0)}
 \ \longrightarrow\ \frac{x}{\sinh x}
 \qquad (h\to0,\ x\ \text{fixed}).
\end{equation}
The peak has width $n/V$ in $\mu$. On this scale, the
holonomy-induced frequency $|\mu|/n$ is comparable to the
spatial gap $\pi/V$. The lowest modes therefore contribute
at leading order to the Fourier integral.

\paragraph{Charge distribution.}
For integer $Q$, the Fourier integrands at $\mu$ and $1-\mu$
are complex conjugates. Combining the two halves of the
integration interval gives
\begin{equation}
\label{eq:ann-dir-project}
 P_n^{\rm D}(Q)
 =2h\int_0^{1/(2h)}dx\,\Phi_n^{\rm D}(hx)\cos(2\pi hQx).
\end{equation}
Throughout this interval $h x^2\leq x/2$. The integrand is
therefore bounded by $C(1+x)e^{-x/2}$. The Taylor remainders of
the exponential and the sine ratio obey the same bound up to
powers of $x$ and the appropriate power of $h$. We may thus expand
these factors at fixed $x$ and integrate each coefficient over
the positive real axis.

The leading integral is
\begin{equation}
\label{eq:ann-transform}
 J(p)=\int_0^\infty dx\,\frac{x\cos(px)}{\sinh x}
 =\frac{\pi^2}{4\cosh^2(\pi p/2)} .
\end{equation}
This follows by differentiating
$\int_0^\infty dx\,\sin(px)/\sinh x=(\pi/2)\tanh(\pi p/2)$
with respect to $p$.
For bounded $\sigma=Q/V$ we keep $p=2\pi n\sigma$ fixed and find
\begin{equation}
\label{eq:ann-profile}
 P_n^{\rm D}(Q)
 =\frac{\pi^2n}{2V\cosh^2(\pi^2n\sigma)}
 \left[1+O(V^{-1})\right].
\end{equation}
Thus the width in charge grows linearly with $V$ at fixed $n$.
The limiting density of $Q/V$ integrates to one and is not
Gaussian. Substituting \eqref{eq:ann-profile} at $n$ and at $1$
into \eqref{eq:srre-identity} gives
\begin{equation}
\label{eq:ann-density-entropy}
\begin{aligned}
 S_n^{\rm D}(Q)-S_n^{\rm D}(\mu=0)
 &=\log\frac{\pi^2}{2V}+\frac{\log n}{1-n}\\
 &\quad+\frac{2}{n-1}\log
 \frac{\cosh(\pi^2 n\sigma)}{\cosh^n(\pi^2\sigma)}
 +O(V^{-1}).
\end{aligned}
\end{equation}

\paragraph{Fixed charge.}
For fixed $Q$ we can also expand the cosine. The required moments
follow from \eqref{eq:ann-transform}:
$J(0)=\pi^2/4$, $-J''(0)=\pi^4/8$ and $J^{(4)}(0)=\pi^6/4$.
Using \eqref{eq:ann-dir-zero} to restore the normalization, we obtain
\begin{equation}
\label{eq:ann-dir-fixed}
\begin{aligned}
 P_n^{\rm D}(Q)
 &=\frac{\pi^2 h}{2}\left[
 1+\frac{\pi^2h}{2}+\pi^4h^2\left(\frac5{12}-Q^2\right)
 +O(h^3)\right],\\
 Z_n^{\rm D}(Q)
 &=\pi h\,e^{1/(6h)}P_n^{\rm D}(Q)
 \left[1+O(e^{-2/h})\right].
\end{aligned}
\end{equation}
The unresolved entropy follows directly from \eqref{eq:ann-dir-zero}:
\begin{equation}
\label{eq:ann-dir-total}
 S_n^{\rm D}(\mu=0)
 =\frac V6\left(1+\frac1n\right)
 +\log\frac{\pi}{V}+\frac{\log n}{1-n}
 +O(e^{-c_n V}),\qquad c_n=2\min(1,1/n).
\end{equation}
With $V\simeq 2\log(2R/\epsilon)$, the leading term reproduces
the standard interval result for $c=2$~\cite{CalabreseCardy2004}. The term of order $V^{-1}$ in $\log P_n^{\rm D}(Q)$ is linear
in $n$ and cancels in the entropy difference. The first term
that distinguishes fixed charges is of order $V^{-2}$:
\begin{equation}
\label{eq:ann-dir-entropy}
 S_n^{\rm D}(Q)-S_n^{\rm D}(\mu=0)
 =\log\frac{\pi^2}{2V}+\frac{\log n}{1-n}
 +\frac{n\pi^4}{V^2}\left(Q^2-\frac7{24}\right)+O(V^{-3}).
\end{equation}

\paragraph{Nonuniformity at the endpoints.}
At fixed $0<\mu<1$, the actions $I_n=-\log Z_n$ have the expansions
\begin{equation}
\label{eq:ann-fixed-hol}
\begin{aligned}
 I_n^{\rm D}(\mu)&=-\frac{1}{h}
 \left(\mu^2-\mu+\frac16\right)-\log[2\sin(\pi\mu)]+o(1),\\
 I_n^{\rm N}(\mu)&=-\frac{1}{h}
 \left(\mu^2-\mu+\frac16\right)+\log[2\sin(\pi\mu)]+o(1).
\end{aligned}
\end{equation}
For $0<\mu\leq1/2$ this amounts to replacing $1/\sinh x$ by
$2e^{-x}$ in \eqref{eq:ann-dir-dual}. The relative error is
exponentially small at fixed $\mu$, but remains of order one at
$x=O(1)$. Denote the Fourier integral obtained from the displayed
Dirichlet terms in \eqref{eq:ann-fixed-hol} by $\widehat Z_n(Q)$.
At fixed $Q$ we find
\begin{equation}
\label{eq:ann-approx}
 \widehat Z_n(Q)=4\pi h^2 e^{1/(6h)}
 \left[1+6h+\bigl(60-\pi^2(1+12Q^2)\bigr)h^2+O(h^3)\right].
\end{equation}
In particular,
\begin{equation}
\label{eq:ann-mismatch}
 \lim_{V\to\infty}\frac{\widehat Z_n(Q)}{Z_n^{\rm D}(Q)}
 =\frac{\displaystyle\int_0^\infty 2xe^{-x}\,dx}
        {\displaystyle\int_0^\infty x\,dx/\sinh x}
 =\frac8{\pi^2}.
\end{equation}
The approximation also gives $\widehat Z_n(\mu=0)=0$ if
extrapolated to the origin, so it cannot be used to normalize
the charge distribution. In four dimensions the Fourier peak is
narrower relative to the scale set by the gap. There the same
order-of-limits issue affects the first boundary correction but
leaves the leading normalization intact, as shown in
Appendix~\ref{AppendixD}.

\subsection{Free Dirac fermion}
\label{two-dimensionalf}

We choose boundary conditions for which the open-channel
fermion has a Ramond zero mode. Its two possible occupations
shift the charge lattice to $\mathbb Z+1/2$. The character
expansion then gives the entropy in each sector at any
$V$~\cite{Gaur_2024_09}.

\paragraph{Boundary conditions and the zero mode.}
Let $y=\rho+\rho_*\in[0,V]$ and impose
$\psi_L=\psi_R$ at both ends. This sets the normal current,
proportional to $\psi_R^\dagger\psi_R-\psi_L^\dagger\psi_L$,
to zero. In the conventions of \eqref{eq:srre-free-bc}, take
$\gamma^\tau=\sigma^1$, $\gamma^y=\sigma^2$ and $\gamma_*=\sigma^3$.
Since the inward normals at the two ends are opposite, the same
gluing condition on the components corresponds to opposite choices
of the local projector:
\begin{equation}
\label{eq:ann-projectors}
 \Pi_{\rm D}=\left.\Pi_-\right|_{y=0}
            =\left.\Pi_+\right|_{y=V}
            =\frac{1-\sigma^1}{2}.
\end{equation}
The domain of the squared Dirac operator is specified by
$\Pi_{\rm D}\psi=\Pi_{\rm D}\slashed D\psi=0$ at the endpoints
\cite{Vassilevich_2003_10,Fursaev:2011zz}. In components this gives
\begin{equation}
\label{eq:ann-mixed}
 \psi_L-\psi_R=0,\qquad
 \partial_y(\psi_L+\psi_R)=0\qquad (y=0,V).
\end{equation}
The Dirichlet and Neumann components give opposite contributions
to $a_1$. Only the Neumann component admits a spatial zero mode.
Unfolding the interval identifies this spatial zero mode with
the Ramond zero mode of a periodic chiral fermion on a circle
of circumference $2V$.

Let $c_0$ annihilate the complex zero mode, and let $c_m$ and $d_m$
annihilate the two charged excitations at $\omega_m=\pi m/V$ for
$m\geq1$. With the usual fermionic anticommutators,
\begin{equation}
\label{eq:ann-dirac-HQ}
\begin{aligned}
 \hat H&=\frac{\pi}{12V}
 +\sum_{m=1}^\infty\omega_m(c_m^\dagger c_m+d_m^\dagger d_m),\\
 \hat Q_A&=c_0^\dagger c_0-\frac12
 +\sum_{m=1}^\infty(c_m^\dagger c_m-d_m^\dagger d_m).
\end{aligned}
\end{equation}
The vacuum energy is $-\sum_{m\geq1}\omega_m=\pi/(12V)$ in
zeta regularization. Charge conjugation exchanges the empty and
occupied zero-mode states, fixing their charges to $-1/2$ and $1/2$.

\paragraph{Projection onto half-integer charges.}
Tracing over the two zero-mode states gives $2\cos(\pi\mu)$.
The Jacobi triple product then yields
\begin{equation}
\label{eq:ann-ramond}
\begin{aligned}
 Z_n^{\rm mix}(\mu)
 &=2\cos(\pi\mu)\,q_{\rm o}^{1/12}
   \prod_{m=1}^\infty(1+u q_{\rm o}^m)(1+u^{-1}q_{\rm o}^m)\\
 &=\frac{1}{\eta(\tau_{\rm o})}
 \sum_{r\in\mathbb Z+1/2}q_{\rm o}^{r^2/2}\,e^{2\pi i\mu r},
 \qquad
 \eta(\tau_{\rm o})=q_{\rm o}^{1/24}
 \prod_{m=1}^\infty(1-q_{\rm o}^m).
\end{aligned}
\end{equation}
Here $\eta$ denotes the Dedekind eta function. The charged moment
is even in $\mu$ and changes sign under
$\mu\to\mu+1$. For $Q\in\mathbb Z+1/2$ the Fourier kernel changes
sign as well. The integrand in \eqref{eq:srre-intro-moments}
therefore has period one, and the projection selects $r=Q$:
\begin{equation}
\label{eq:ann-ramond-sector}
 Z_n^{\rm mix}(Q)=\frac{e^{-\pi^2 n Q^2/V}}{\eta(i\pi n/V)} .
\end{equation}
The charge dependence of $\log Z_n^{\rm mix}(Q)$ is linear in
$n$ and cancels in the R\'enyi entropy. Thus equipartition is
exact at finite volume:
\begin{equation}
\label{eq:ann-ramond-entropy}
 S_n^{\rm mix}(Q)
 =\frac{n\log\eta(i\pi/V)-\log\eta(i\pi n/V)}{1-n}.
\end{equation}
Using $\eta(-1/\tau)=\sqrt{-i\tau}\,\eta(\tau)$ gives
\begin{equation}
\label{eq:ann-ramond-limit}
 S_n^{\rm mix}(Q)
 =\frac V{12}\left(1+\frac1n\right)
 +\frac12\log\frac{\pi}{V}+\frac{\log n}{2(1-n)}
 +O(e^{-c_n V}),
\end{equation}
in agreement with \eqref{eq:srre-2d-fermion-entropy}
and \cite{Gaur_2024_09}. In contrast, the long-range
fermion chain of \cite{Ares:2022hdh} exhibits charge
dependence at subleading orders.

One can equivalently project on the double cover of the holonomy
circle. A unit shift exchanges the sheets and the moment has
period two. With normalized measure $d\mu/2$,
the two sheets contribute equally:
\begin{equation}
\label{eq:ann-cover}
 \frac12\int_0^2 d\mu\,Z_n^{\rm mix}(\mu)e^{-2\pi i\mu Q}
 =\int_0^1 d\mu\,Z_n^{\rm mix}(\mu)e^{-2\pi i\mu Q}
 = Z_n^{\rm mix}(Q).
\end{equation}
Redefining $\hat Q_A'=\hat Q_A-1/2$ makes the
moment periodic on the original circle, but charge conjugation
then acts as $\hat Q_A'\to-\hat Q_A'-1$. These are two ways of
describing the mixed anomaly discussed in Section~\ref{sec:srre-saddle}.

\section{The scalar zero mode and endpoint regularization}
\label{regofzero}

The pole in \eqref{eq:ann-neumann} persists at finite $V$. Its
origin is the infinite range of the spatially constant field,
rather than the length of the interval. We first evaluate the
zero-mode contribution at noninteger holonomy and then examine
the charge projection.

\paragraph{The zero mode as a free particle.}
The spatially constant mode of a noncompact complex scalar is a
free particle on $\mathbb C$. We use $z=r e^{i\theta}$ for its
position, choosing $z$ proportional to the constant mode of
$\bar\phi$. The Hamiltonian is
$\hat H_0=-\nabla_z^2/(2M)$ and the charge generates rotations,
$\hat Q_0=-i\partial_\theta$. The mass $M$ depends on the
normalization of $z$. With $\beta=2\pi n$ the
heat kernel is
\begin{equation}
\label{eq:ann-plane}
 K_\beta(z,z')=\frac{M}{2\pi\beta}
 \exp\!\left[-\frac{M}{2\beta}|z-z'|^2\right].
\end{equation}
The holonomy rotates $z$ by $2\pi\mu$. For $\mu\notin\mathbb Z$
only the origin is fixed by this rotation, and the integral
\begin{equation}
\label{eq:ann-zm}
\begin{aligned}
 Z_n^0(\mu)
 &=\int_{\mathbb C}d^2z\,K_\beta(z,e^{2\pi i\mu}z)\\
 &=\frac{M}{\beta}\int_0^\infty r\,dr\,
   e^{-2Mr^2\sin^2(\pi\mu)/\beta}
 =\frac{1}{4\sin^2(\pi\mu)}
\end{aligned}
\end{equation}
converges. This is the zero-mode factor in \eqref{eq:ann-neumann}.
At integer $\mu$ every point is fixed and the integral diverges
in proportion to the area of the target space. For $\mu\notin\mathbb Z$ the twisted heat-kernel integral \eqref{eq:ann-zm}
is finite. The corresponding operator $e^{-\beta\hat H_0}$, however, has infinite
trace norm.

Fixing the zero-mode charge fixes the angular momentum but
leaves the radial direction noncompact. To see this explicitly,
restrict the position integral to $|z|\leq L$ and project onto
zero-mode charge $j\in\mathbb Z$ before taking $L\to\infty$.
The angular Fourier integral gives
\begin{equation}
\label{eq:ann-radial}
 \int_0^1 d\mu\, e^{-2\pi i j\mu}
 \int_{|z|\leq L}d^2z\,K_\beta(z,e^{2\pi i\mu}z)
 =\frac12\int_0^{ML^2/\beta}dv\,e^{-v}I_{|j|}(v)
 \sim L\sqrt{\frac{M}{2\pi\beta}} .
\end{equation}
Here $I_{|j|}$ is the modified Bessel function and we used
$e^{-v}I_{|j|}(v)\sim(2\pi v)^{-1/2}$ at fixed $j$. Thus every
charge sector has an infrared divergence.

\paragraph{Cutting off the Fourier integral.}
Consider instead the holonomy cutoff in \eqref{scalar-fourier-cutoff}.
For $0<\varepsilon<1/2$ and $Q\in\mathbb Z$ it gives
\begin{equation}
\label{eq:ann-Ncut}
 Z_{n,\varepsilon}^{\rm N}(Q)
 =\int_\varepsilon^{1-\varepsilon}d\mu\,
 \frac{Z_n^{\rm D}(\mu)e^{-2\pi i\mu Q}}{4\sin^2(\pi\mu)} .
\end{equation}
Over this interval $\sin^2(\pi\mu)\geq\sin^2(\pi\varepsilon)$,
so the integral over $r$ in \eqref{eq:ann-zm} converges uniformly.
The truncated integral, however, no longer implements an exact
charge projection.

At fixed $n$ and $V$ the divergence and the finite part can both
be computed. For $m\in\mathbb Z$,
\begin{equation}
\label{eq:ann-coeff}
\begin{aligned}
 \int_\varepsilon^{1-\varepsilon}
 \frac{\cos(2\pi m\mu)}{4\sin^2(\pi\mu)}\,d\mu
 &=\frac{\cot(\pi\varepsilon)}{2\pi}
 -\frac12\int_\varepsilon^{1-\varepsilon}
 \frac{\sin^2(\pi m\mu)}{\sin^2(\pi\mu)}\,d\mu\\
 &=\frac{1}{2\pi^2\varepsilon}-\frac{|m|}{2}
   +O\!\left(\varepsilon(1+m^2)\right).
\end{aligned}
\end{equation}
The full-period integral of the squared sine ratio is $|m|$,
by orthogonality of the $|m|$ terms in a geometric sum.
The ratio is bounded in absolute value by $|m|$ before squaring.
Denoting the total charge carried by the nonzero spatial
modes by $j$, we expand $Z_n^{\rm D}(\mu)$ in charge
sectors and obtain
\begin{equation}
\label{eq:ann-finite-part}
 Z_{n,\varepsilon}^{\rm N}(Q)
 =\frac{Z_n^{\rm D}(\mu=0)}{2\pi^2\varepsilon}
 -\frac12\sum_{j\in\mathbb Z}|Q-j|\,Z_n^{\rm D}(j)
 +O(\varepsilon).
\end{equation}
The Dirichlet gap ensures that the second moment of $j$ is finite.
The leading divergence is independent of $Q$. Subtracting it in
this symmetric cutoff prescription leaves a strictly negative
finite part. It cannot be interpreted as a fixed-charge partition
function or used to define a normalized sector density matrix.

\paragraph{Order of limits.}
The relevant comparison at large $V$ is between $\varepsilon$
and the width $h=n/V$ found in Appendix~\ref{sec:ann-scalar}.
For fixed $Q$ and $\varepsilon\ll h\ll1$,
\begin{equation}
\label{eq:ann-Nnarrow}
 Z_{n,\varepsilon}^{\rm N}(Q)
 =\frac{h}{2\pi\varepsilon}e^{1/(6h)}
 \left[1+O(\varepsilon/h)+O(e^{-2/h})\right].
\end{equation}
Indeed, \eqref{eq:ann-dir-product} gives
$\langle j^2\rangle_{\rm D}
=\tfrac12\sum_{m\geq1}\sinh^{-2}(\pi^2hm)=O(h^{-2})$,
where the average is taken with $P_n^{\rm D}(j)$. At fixed $Q$, the bound
$\langle |Q-j|\rangle_{\mathrm D}
\le |Q|+\sqrt{\langle j^2\rangle_{\mathrm D}}$
shows that the finite part of \eqref{eq:ann-finite-part} is of relative order
$O(\varepsilon/h)$. Summing the error in (B.5) with $m=Q-j$
gives a relative error of $O((\varepsilon/h)^2)$.
For $\varepsilon\ll h\ll1$, substituting (A.6) into (B.6)
therefore yields \eqref{eq:ann-Nnarrow}.

If $\varepsilon$ is held fixed as $h\to0$, the cutoff excludes
the peak. The dominant contributions now come from the two
ends of the integration interval. Expanding the exponent in
\eqref{eq:ann-fixed-hol} about $\varepsilon$ and $1-\varepsilon$
gives
\begin{equation}
\label{eq:ann-Nfixed}
 Z_{n,\varepsilon}^{\rm N}(Q)
 = h\,e^{(1/6-\varepsilon+\varepsilon^2)/h}
 \left[\frac{\cos(2\pi Q\varepsilon)}
 {(1-2\varepsilon)\sin(\pi\varepsilon)}+O(h)\right].
\end{equation}
At fixed nonzero $\varepsilon$, even the exponential rate depends
on where the Fourier integral is cut off.

\section{Open- and closed-string channel duality}
\label{AppendixC}

The same annulus can be quantized in two ways. In the open
channel the holonomy rotates the states in the thermal trace.
In the closed channel it twists the field around the spatial
circle. For the complex scalar the latter description makes it
possible to identify the mode responsible for the discrepancy
in \eqref{eq:ann-mismatch}. We take $0<\mu<1$ and impose the
same boundary condition $B=\mathrm D$ or $\mathrm N$ at both ends.
For the Dirac fermion, see Appendix~\ref{two-dimensionalf} for the
open channel and \cite{Gaur_2024_09} for the closed channel.

\begin{figure}[!htbp]
 \centering
 \begin{minipage}[c]{0.35\linewidth}
  \centering
  \includegraphics[width=0.82\linewidth]{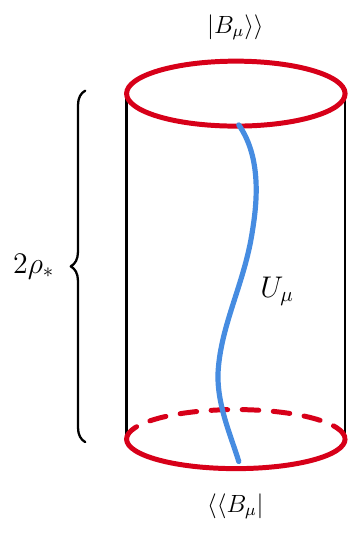}
 \end{minipage}\hspace{0.035\linewidth}%
 \begin{minipage}[c]{0.52\linewidth}
  \centering
  \includegraphics[width=0.96\linewidth]{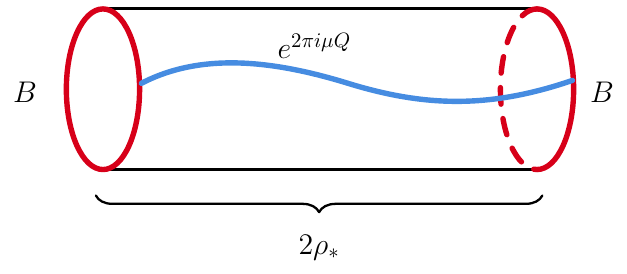}
 \end{minipage}
 \caption{Two quantizations of the annulus. In the open channel
 (right) the symmetry operator is inserted in the trace over the
 interval of length $2\rho_*$. In the closed channel (left) the
 same line imposes a twist on the circle, and the two boundary
 states are separated by Euclidean time $2\rho_*$.}
 \label{fig:ann-channels}
\end{figure}

\subsection{The open channel}
\label{sec:ann-open}

In the open channel of figure~\ref{fig:ann-channels}, Euclidean
time has period $\beta=2\pi n$. The oscillator contribution to
the trace can be evaluated in the basis of standing waves on
$0\leq y\leq V$~\cite{Michel_2016}. With $\omega_m=\pi m/V$,
the nonzero modes are
\begin{equation}
\label{eq:ann-wave}
\begin{aligned}
 \phi_{\rm osc}(y,t)
 &=\sum_{m=1}^\infty\frac{f_m^B(y)}{\sqrt{2\omega_m}}
 \left(a_m e^{-i\omega_m t}+b_m^\dagger e^{i\omega_m t}\right),\\
 f_m^{\rm D}(y)&=\sqrt{\frac2V}\sin(\omega_m y),\qquad
 f_m^{\rm N}(y)=\sqrt{\frac2V}\cos(\omega_m y).
\end{aligned}
\end{equation}
Here $t$ is Lorentzian time. Only the wave functions depend on
$B$. In terms of the occupation numbers $N_m^a$ and $N_m^b$,
\begin{equation}
\label{eq:ann-Hosc}
 \hat H_{\rm osc}=-\frac{\pi}{12V}
 +\sum_{m=1}^\infty\omega_m(N_m^a+N_m^b),\qquad
 \hat Q_{\rm osc}=\sum_{m=1}^\infty(N_m^a-N_m^b).
\end{equation}
The two geometric sums at each $m$ give
\begin{equation}
\label{eq:ann-open}
\begin{aligned}
 Z_{\rm osc}^{\rm open}(\mu)
 &=\operatorname{tr}_{\rm osc}
 \left(e^{-2\pi n\hat H_{\rm osc}}u^{\hat Q_{\rm osc}}\right)
 =q_{\rm o}^{-1/12}\prod_{m=1}^\infty
 \frac{1}{(1-uq_{\rm o}^m)(1-u^{-1}q_{\rm o}^m)},\\
 Z_{\rm DD}^{\rm open}(\mu)&=Z_{\rm osc}^{\rm open}(\mu),\qquad
 Z_{\rm NN}^{\rm open}(\mu)
 =\frac{Z_{\rm osc}^{\rm open}(\mu)}{4\sin^2(\pi\mu)} .
\end{aligned}
\end{equation}
The extra Neumann factor is the twisted integral
\eqref{eq:ann-zm}. In the closed channel there is no zero
frequency at noninteger $\mu$. We shall see how the same factor
arises from the boundary states.

\subsection{The closed channel}
\label{sec:ann-closed}

We now take the interval direction as Euclidean time. The
closed-channel spatial circle has circumference $2\pi n$ and
the propagation time is $V$. We orient the circle so that
\begin{equation}
\label{eq:ann-twist}
 \phi(x+2\pi n,\tau)=u\,\phi(x,\tau),\qquad
 k_m=\frac{m+\mu}{n},\qquad
 \widetilde\omega_m=|k_m|,\qquad m\in\mathbb Z .
\end{equation}
Reversing the orientation sends $\mu$ to $-\mu$ and leaves
the amplitude invariant. Each complex Fourier mode contains a
pair of oscillators of opposite charges. At $\tau=0$ we write
\begin{equation}
\label{eq:ann-closed-mode}
\begin{aligned}
 \phi(x,0)&=\sum_{m\in\mathbb Z}
 \frac{a_m+b_m^\dagger}{\sqrt{4\pi n\widetilde\omega_m}}\,e^{ik_m x},\\
 \partial_\tau\phi(x,0)&=-\sum_{m\in\mathbb Z}
 \sqrt{\frac{\widetilde\omega_m}{4\pi n}}\,
 (a_m-b_m^\dagger)e^{ik_m x}.
\end{aligned}
\end{equation}
The oscillators here refer to the twisted circle, not to the
standing waves in \eqref{eq:ann-wave}. The two sets of positive
frequencies are $(m+\mu)/n$ and $(m+1-\mu)/n$ with $m\geq0$.
The vacuum energy is therefore
\begin{equation}
\label{eq:ann-closed-vac}
 E_0(\mu)=\frac{\zeta_{\rm H}(-1,\mu)+\zeta_{\rm H}(-1,1-\mu)}{n}
 =\frac{1}{n}\left[\mu(1-\mu)-\frac16\right],
\end{equation}
where $\zeta_{\rm H}$ is the Hurwitz zeta function.

\paragraph{Boundary states.}
At $\tau=0$ the Dirichlet state is annihilated by $\phi$ and
$\bar\phi$, and the Neumann state by their normal derivatives.
Writing $\sigma_{\rm D}=-1$ and $\sigma_{\rm N}=1$, we obtain
\begin{equation}
\label{eq:ann-glue}
 (a_m-\sigma_B b_m^\dagger)|B_\mu\rangle\!\rangle
 =(b_m-\sigma_B a_m^\dagger)|B_\mu\rangle\!\rangle=0 .
\end{equation}
These equations determine the state up to its overlap $g_B(\mu)$
with the twisted vacuum:
\begin{equation}
\label{eq:ann-bstate}
 |B_\mu\rangle\!\rangle
 =g_B(\mu)\exp\!\left(\sigma_B\sum_{m\in\mathbb Z}
                  a_m^\dagger b_m^\dagger\right)|0_\mu\rangle .
\end{equation}
Each pair has energy $2\widetilde\omega_m$. Since the same state
appears at both ends, the signs $\sigma_B$ cancel in the overlap.
Summing over the number of pairs gives
\begin{equation}
\label{eq:ann-pairs}
\begin{aligned}
 Z_{BB}^{\rm closed}(\mu)
 &=\langle\!\langle B_\mu|e^{-V\hat H_\mu}|B_\mu\rangle\!\rangle\\
 &=|g_B(\mu)|^2 e^{-V E_0(\mu)}
   \prod_{m\in\mathbb Z}\frac{1}{1-e^{-2V\widetilde\omega_m}}\\
 &=|g_B(\mu)|^2\,\frac{e^{-V E_0(\mu)}}{1-e^{-2\mu/h}}\,
   \mathcal P_h(\mu),
\end{aligned}
\end{equation}
where the last line separates the $m=0$ mode and uses the
product in \eqref{eq:ann-dir-dual}.

\paragraph{Matching the two channels.}
To fix $g_B(\mu)$, we express the open-channel trace in terms
of the Jacobi theta function. Our convention is
\begin{equation}
\label{eq:ann-theta}
 \vartheta_1(z|\tau)=2q^{1/8}\sin(\pi z)
 \prod_{m=1}^\infty(1-q^m)(1-e^{2\pi i z}q^m)
 (1-e^{-2\pi i z}q^m),\qquad q=e^{2\pi i\tau}.
\end{equation}
With $\tau_{\rm o}=i\pi h$ the Dirichlet trace becomes
\begin{equation}
\label{eq:ann-eta-ratio}
 Z_{\rm DD}^{\rm open}(\mu)
 =2\sin(\pi\mu)\frac{\eta(\tau_{\rm o})}
                         {\vartheta_1(\mu|\tau_{\rm o})}.
\end{equation}
Set $\tau_{\rm c}=-1/\tau_{\rm o}$, so that
$q_{\rm c}=e^{2\pi i\tau_{\rm c}}=e^{-2/h}$.
The modular transformations
\begin{equation}
\label{eq:ann-modular}
\begin{aligned}
 \eta(-1/\tau)&=\sqrt{-i\tau}\,\eta(\tau),\\
 \vartheta_1(z/\tau|-1/\tau)
 &=-i\sqrt{-i\tau}\,e^{i\pi z^2/\tau}\vartheta_1(z|\tau)
\end{aligned}
\end{equation}
give
\begin{equation}
\label{eq:ann-match}
\begin{aligned}
 Z_{\rm DD}^{\rm open}(\mu)
 &=-2i\sin(\pi\mu)\,e^{\mu^2/h}
   \frac{\eta(\tau_{\rm c})}
        {\vartheta_1(\mu/\tau_{\rm o}|\tau_{\rm c})}\\
 &=e^{(1/6+\mu^2)/h}
   \frac{\sin(\pi\mu)}{\sinh(\mu/h)}\,\mathcal P_h(\mu)\\
 &=2\sin(\pi\mu)\,\frac{e^{-V E_0(\mu)}}{1-e^{-2\mu/h}}\,
   \mathcal P_h(\mu).
\end{aligned}
\end{equation}
The second line proves \eqref{eq:ann-dir-dual}. Comparing the
last line with \eqref{eq:ann-pairs} and using \eqref{eq:ann-open}
for Neumann conditions fixes the two vacuum overlaps:
\begin{equation}
\label{eq:ann-overlaps}
 |g_{\rm D}(\mu)|^2=2\sin(\pi\mu),\qquad
 |g_{\rm N}(\mu)|^2=\frac{1}{2\sin(\pi\mu)}.
\end{equation}
Thus $|g_{\rm N}|^2/|g_{\rm D}|^2$ reproduces the open-channel
zero-mode factor $1/[4\sin^2(\pi\mu)]$.

At fixed $0<\mu<1$, the twisted vacuum dominates the
closed-channel amplitude as $V\to\infty$. This approximation,
however, is nonuniform near the endpoints of the holonomy
interval. Near $\mu=0$, the operator $a_0^\dagger b_0^\dagger$
creates the lightest oscillator pair, with excitation energy
$2\mu/n$. A state containing $r$ such pairs contributes a
factor $e^{-2rx}$ relative to the vacuum, where $x=V\mu/n$.
At fixed $x$, these contributions survive the large-$V$ limit.
Summing over $r=0,1,\ldots$ restores precisely the factor
$(1-e^{-2x})^{-1}$ omitted in the fixed-holonomy approximation.

Near $\mu=1$, the lightest mode in \eqref{eq:ann-twist}
has $m=-1$ and frequency $\widetilde\omega_{-1}=(1-\mu)/n$.
The corresponding sum over oscillator pairs gives the factor
$[1-e^{-2(1-\mu)/h}]^{-1}$ contained in
$\mathcal P_h(\mu)$ in \eqref{eq:ann-pairs}.
Since a unit shift of $\mu$ simply relabels the modes,
the two endpoints represent the same holonomy approached
from opposite sides.

At either endpoint, the sum over the lightest oscillator
pairs has a simple pole. For Dirichlet boundary conditions,
the simple zero of $|g_{\rm D}(\mu)|^2$ cancels this pole,
leaving the finite peak described by \eqref{eq:ann-scaling}.
For Neumann boundary conditions, $|g_{\rm N}(\mu)|^2$ itself
has a simple pole, giving rise to the double pole in
\eqref{eq:ann-neumann}.

\section{High-temperature expansion for the four-dimensional Dirichlet scalar}
\label{AppendixD}

For the four-dimensional complex scalar, the expansion at fixed
holonomy in \eqref{hadamard-four-dimensional-boundary} contains a
term proportional to $\mathcal A_b|\mu|/n$, where
$\mathcal A_b=A_b\coth\rho_*$. On the scale
$|\mu|\sim n^{3/2}/\sqrt V$ this term would give a correction of
order $\sqrt n$ to the entropy difference. We show that the
Dirichlet gap cuts off the sum over thermal windings before such a
term can arise. The first boundary correction comes instead from
the area term in the heat trace and is of order $n\log n$.
Throughout this appendix we take $n\to0^+$ at fixed $\rho_*$ and
set the hyperbolic radius to one.

\paragraph{The Dirichlet spectrum.}
The spatial operator including the conformal coupling is
$L=-\nabla_{H^3}^2-1$. Writing an eigenfunction as
$\phi(\rho,\Omega)=f_\ell(\rho)Y_{\ell m}(\Omega)/\sinh\rho$,
we obtain
\begin{equation}
\label{eq:dir4-radial}
 \left[-\frac{d^2}{d\rho^2}
       +\frac{\ell(\ell+1)}{\sinh^2\rho}\right]f_\ell
 =\omega^2 f_\ell,\qquad
 f_\ell(\rho)=O(\rho^{\ell+1})\quad(\rho\to0),\qquad
 f_\ell(\rho_*)=0 .
\end{equation}
For $\ell=0$ this is the Dirichlet problem on an interval of
length $\rho_*$. The lowest frequency is $\omega_1=\pi/\rho_*$. We denote the
eigenvalues of $L$ by $\omega_j^2$, counting each radial level
with multiplicity $2\ell+1$.

Each spatial mode of a complex scalar gives two oscillators of
charges $+1$ and $-1$. The vacuum factor cancels in the ratio
\begin{equation}
\label{eq:dir4-product}
 \Phi_n(\mu)=\frac{Z_n(\mu)}{Z_n(\mu=0)}
 =\prod_j\frac{(1-e^{-2\pi n\omega_j})^2}
 {(1-e^{-2\pi n\omega_j+2\pi i\mu})
  (1-e^{-2\pi n\omega_j-2\pi i\mu})}.
\end{equation}
This is the product form of \eqref{eq:srre-scalar-action}.
The nearest poles lie at $\mu=\pm i n\omega_1$. Thus the radius
of convergence of the Taylor expansion about $\mu=0$ shrinks
with $n$, but remains large compared with the width of the
Fourier integral.

It is useful to group the terms in $\log\Phi_n$ by their winding
number $k$ around the thermal circle. Defining the single-particle
trace $\mathcal T(s)=\sum_j e^{-2\pi s\omega_j}$, we find
\begin{equation}
\label{eq:dir4-windings}
 \log\Phi_n(\mu)
 =2\sum_{k=1}^\infty\frac{\mathcal T(nk)}{k}
       [\cos(2\pi k\mu)-1]
 =-4\sum_{k=1}^\infty\frac{\mathcal T(nk)}{k}\sin^2(\pi k\mu).
\end{equation}
The gap implies $\mathcal T(s)=O(e^{-2\pi\omega_1 s})$ as
$s\to\infty$. Hence windings with $k\gg 1/(n\omega_1)$ are
exponentially suppressed. In the region that dominates the Fourier integral, the phase
$2\pi k\mu$ is still small when this suppression sets in.

\paragraph{The boundary correction to the charge variance.}
The single-particle trace counts each spatial mode once.
Accordingly, the heat trace of $L$ is
$K_{\rm D}(t)=\sum_j e^{-t\omega_j^2}
=\tfrac12 e^t K_{H^3}(t)$ in the conventions of \eqref{fe}.
For Dirichlet boundary conditions~\cite{Vassilevich_2003_10},
\begin{equation}
\label{eq:dir4-heat}
 K_{\rm D}(t)=\frac{V}{(4\pi t)^{3/2}}
              -\frac{A_b}{16\pi t}+O(t^{-1/2}),
 \qquad t\to0^+ .
\end{equation}
The conformal shift first affects the term of order $t^{-1/2}$.
Using the proper-time representation of $e^{-2\pi s\omega_j}$
gives
\begin{equation}
\label{eq:dir4-trace}
\begin{aligned}
 \mathcal T(s)
 &=s\sqrt{\pi}\int_0^\infty\frac{dt}{t^{3/2}}\,
       e^{-\pi^2s^2/t}K_{\rm D}(t)\\
 &=\frac{c_V}{s^3}-\frac{c_b}{s^2}+O(s^{-1}),
 \qquad c_V=\frac{V}{8\pi^5},\qquad c_b=\frac{A_b}{32\pi^3}.
\end{aligned}
\end{equation}
The second line holds as $s\to0^+$. The gap ensures that $K_{\mathrm D}(t)$ decays exponentially
at large $t$, so the $O(t^{-1/2})$ bound on the remainder
in~\eqref{eq:dir4-heat} extends to all $t>0$. Its contribution to~\eqref{eq:dir4-trace} is
bounded by $Cs\int_0^\infty t^{-2}e^{-\pi^2s^2/t}\,dt=O(s^{-1})$.

Differentiating \eqref{eq:dir4-windings} twice gives
\begin{equation}
\label{eq:dir4-kappa-sum}
 \kappa_n=-\left.\partial_\mu^2\log\Phi_n(\mu)\right|_{\mu=0}
 =4\pi^2\operatorname{Var}_{\mathcal M_n}(Q)
 =8\pi^2\sum_{k=1}^\infty k\,\mathcal T(nk).
\end{equation}
The volume term in \eqref{eq:dir4-trace} gives a convergent sum
$\sum_k k^{-2}$. The area term gives a divergent sum $\sum_k k^{-1}$, so its
contribution depends on how far the small-$s$ expansion can be
used. The range $1\ll k\ll 1/n$ produces $\log(1/n)$.
Windings with $nk$ of order one probe the full spectrum and fix
the finite part of the sum.

To separate these contributions, write
\begin{equation}
\label{eq:dir4-subtraction}
 F(s)=s\mathcal T(s)-\frac{c_V}{s^2}
                   +\frac{c_b e^{-s}}{s}.
\end{equation}
The factor $e^{-s}$ makes the area subtraction integrable at
infinity and allows us to sum it explicitly. We add back exactly
the same term in \eqref{eq:dir4-kappa-sum}, obtaining
\begin{equation}
\label{eq:dir4-split}
 \kappa_n=\frac{8\pi^2 c_V}{n^3}\zeta(2)
 +\frac{8\pi^2 c_b}{n^2}\log(1-e^{-n})
 +\frac{8\pi^2}{n^2}\,n\sum_{k=1}^\infty F(nk).
\end{equation}
By \eqref{eq:dir4-trace}, $F(s)$ is bounded at the origin.
At infinity it falls off as $s^{-2}$. The last sum, including
the factor $n$, therefore converges to the integral of $F$.
Since $\log(1-e^{-n})=\log n+O(n)$, we obtain
\begin{equation}
\label{eq:dir4-kappa}
 \kappa_n=\frac{V}{6\pi n^3}
 +\frac{A_b}{4\pi n^2}\log n
 +\frac{C_{\rm sp}}{n^2}+o(n^{-2}),
 \qquad
 C_{\rm sp}=8\pi^2\int_0^\infty F(s)\,ds .
\end{equation}
The Dirichlet boundary reduces the variance, as expected from the
negative area term in \eqref{eq:dir4-heat}. The two local heat
coefficients fix the volume term and the logarithm, whereas
$C_{\rm sp}$ depends on the full spatial spectrum. The choice of damping factor in~\eqref{eq:dir4-subtraction} does not affect this
coefficient.

\paragraph{The Gaussian approximation.}
We now check that the corrections to the Gaussian do not compete
with the boundary term in \eqref{eq:dir4-kappa}. Set
$\Lambda_n=V/n^3$, $x=\sqrt{\Lambda_n}\,\mu$ and
$q=Q/\sqrt{\Lambda_n}$. Each term in \eqref{eq:dir4-windings}
is nonpositive. Keeping only $k=1$ and using
$|\sin(\pi\mu)|\geq2|\mu|$ on the Fourier interval gives
\begin{equation}
\label{eq:dir4-tail}
 0<\Phi_n(\mu)\leq
 \exp[-16\mu^2\mathcal T(n)]\leq e^{-c x^2},
 \qquad |\mu|\leq\tfrac12 ,
\end{equation}
where $c>0$ is independent of sufficiently small $n$.

The fourth derivative at the origin,
$D_{4,n}\equiv\left.\partial_\mu^4\log\Phi_n(\mu)\right|_{\mu=0}$,
controls the error in the quadratic approximation.
Unlike $s\mathcal T(s)$, the function $s^3\mathcal T(s)$ is
integrable at both ends. We can thus take the limit directly
in the Riemann sum:
\begin{equation}
\label{eq:dir4-fourth}
\begin{aligned}
 n^4 D_{4,n}
 &=32\pi^4 n\sum_{k=1}^\infty(nk)^3\mathcal T(nk)\\
 &\longrightarrow 32\pi^4\int_0^\infty s^3\mathcal T(s)\,ds
 =12\sum_j\frac{1}{\omega_j^4}.
\end{aligned}
\end{equation}
In particular, $D_{4,n}=O(n^{-4})$. The inequality
$0\leq\cos u-1+u^2/2\leq u^4/24$ applied term by term in
\eqref{eq:dir4-windings} gives
\begin{equation}
\label{eq:dir4-log-error}
 0\leq\log\Phi_n(\mu)+\tfrac12\kappa_n\mu^2
 \leq\frac{\mu^4}{24}D_{4,n}
 \leq C n^2 x^4 .
\end{equation}
Using $1-e^{-u}\leq u$ for $u\geq0$ together with
\eqref{eq:dir4-tail}, we obtain on the entire Fourier interval
\begin{equation}
\label{eq:dir4-error}
 0\leq\Phi_n(\mu)-e^{-\kappa_n\mu^2/2}
 \leq C n^2 x^4 e^{-c x^2}.
\end{equation}

After the change of variables to $x$, each derivative with respect
to $q$ inserts a factor $-2\pi i x$ in the Fourier integral.
The bound \eqref{eq:dir4-error} remains integrable with these
extra powers of $x$. Extending the Gaussian integral to the real
line introduces only an exponentially small error. Since
$\kappa_n/\Lambda_n\to1/(6\pi)$, the rescaled Gaussian transform
is bounded away from zero on every compact interval of $q$.
It follows that
\begin{equation}
\label{eq:dir4-projection}
\begin{aligned}
 P_n(Q)&=\sqrt{\frac{2\pi}{\kappa_n}}\,
 \exp\!\left(-\frac{2\pi^2Q^2}{\kappa_n}\right)
 [1+r_n(q)],\\
 \sup_{|q|\leq M}|\partial_q^j r_n(q)|&=O(n^2),
 \qquad j=0,1,2 ,
\end{aligned}
\end{equation}
for any fixed $M$. Here we use the symmetric Fourier integral
in \eqref{eq:srre-fourier} to interpolate between integer charges.

\paragraph{Fixed charge.}
At fixed $Q$ the Gaussian exponent is $O(n^3)$.
Thus only the normalization of the Gaussian contributes to
$\log P_n(Q)$ through order $n$. The curvature, on the other hand,
comes from the exponent. Since $\partial_Q=\Lambda_n^{-1/2}\partial_q$,
\eqref{eq:dir4-projection} gives
\begin{equation}
\label{eq:dir4-fixed}
 \log P_n(Q)=\frac12\log\frac{2\pi}{\kappa_n}+O(n^2),
 \qquad
 \partial_Q^2\log Z_n(Q)=-\frac{4\pi^2}{\kappa_n}+O(n^5).
\end{equation}
Substituting \eqref{eq:dir4-kappa} into \eqref{eq:dir4-fixed}
and using \eqref{eq:srre-identity}, we obtain
\begin{equation}
\label{eq:dir4-result}
\begin{aligned}
 S_n(Q)-S_n(\mu=0)
 &=\frac32\log n+\frac12\log\frac{12\pi^2}{V}
 +\left(\frac32-\frac{3A_b}{4V}\right)n\log n\\
 &\quad+n\left[\frac12\log\frac{12\pi^2}{V}
 -\frac{3\pi C_{\rm sp}}{V}-\log p(Q)\right]+o(n),\\
 \partial_Q^2\log Z_n(Q)
 &=-\frac{24\pi^3}{V}n^3+\frac{36\pi^3 A_b}{V^2}n^4\log n
 +\frac{144\pi^4 C_{\rm sp}}{V^2}n^4+o(n^4).
\end{aligned}
\end{equation}
The term $-n\log p(Q)$ comes from normalizing the density matrix
in the charge sector at $n=1$. It has no counterpart in the
curvature of $\log Z_n(Q)$.

\paragraph{Origin of the discrepancy.}
For the Dirichlet scalar the next term in the small-$s$ expansion
of $\mathcal T(s)$ is $\mathcal A_b/(12\pi^3s)$, as follows from
\eqref{eq:srre-dirichlet} after including the conformal shift.
If we use this term for all windings in
\eqref{eq:dir4-windings}, its contribution to $\log\Phi_n$ is
\begin{equation}
\label{eq:dir4-cusp}
 -\frac{\mathcal A_b}{3\pi^3 n}
 \sum_{k=1}^\infty\frac{\sin^2(\pi k\mu)}{k^2}
 =-\frac{\mathcal A_b}{6\pi n}\bigl(|\mu|-\mu^2\bigr),
 \qquad |\mu|\leq\tfrac12 .
\end{equation}
This is precisely the cusp in
\eqref{hadamard-four-dimensional-boundary}, with the sign reversed
because $\log\Phi_n(\mu)=I_n(0)-I_n(\mu)$.
The term linear in $|\mu|$ comes from windings of order
$1/|\mu|$. On the Fourier scale these are of order $n^{-3/2}$
at fixed $V$, where the exact trace is already exponentially small.
For $k\lesssim 1/n$, the bound $|\sin(\pi k\mu)|\leq\pi k|\mu|$
limits the contribution in \eqref{eq:dir4-cusp} to
$O(\mu^2/n^2)=O(n)$. This explains why no $\sqrt n$ term remains.

The same distinction accounts for the change in the logarithmic
coefficient. In the truncated area term the Fourier phase cuts off
the harmonic sum at $k\sim1/|\mu|$, giving
$\log(1/|\mu|)=\tfrac32\log(1/n)+O(1)$ at fixed nonzero $x$.
In the exact trace the gap cuts off the sum at $k\sim1/n$, giving
$\log(1/n)+O(1)$. The boundary contribution to the coefficient of
$n\log n$ in the entropy difference thus changes from
$-9A_b/(8V)$ in the truncated calculation
\eqref{hadamard-log-coefficients} to $-3A_b/(4V)$ in the exact
result \eqref{eq:srre-scalar-exact}.

Finally, if we remove the radial cutoff \emph{after} the small-$n$
expansion, $A_b/V\to2$. The boundary contribution to the coefficient
of $n\log n$ in the entropy difference then cancels the $3/2$ from
the expansion of $1/(1-n)$.

\bibliographystyle{JHEP}
\bibliography{biblio}
\end{document}